\documentclass{article}

\usepackage{amsmath,amssymb}
\usepackage{booktabs}
\usepackage{graphicx}
\usepackage{multirow}
\usepackage{tabularx}
\usepackage{array}
\usepackage{comment}
\usepackage{float}
\usepackage{pdflscape}
\usepackage{tabularx}
\usepackage{pifont}

\usepackage{placeins}

\usepackage{arxiv}

\usepackage[utf8]{inputenc} % allow utf-8 input
\usepackage[T1]{fontenc}    % use 8-bit T1 fonts
\usepackage{hyperref}       % hyperlinks
\usepackage{url}            % simple URL typesetting
\usepackage{booktabs}       % professional-quality tables
\usepackage{amsfonts}       % blackboard math symbols
\usepackage{nicefrac}       % compact symbols for 1/2, etc.
\usepackage{microtype}      % microtypography
\usepackage{lipsum}		% Can be removed after putting your text content
\usepackage{graphicx}
\usepackage{natbib}
\usepackage{doi}

\title{\normalfont\bfseries
Intelligent Event-Safe Cyber-Physical Attack Detection and
Localization in Critical Water Infrastructure: A Cross-Dataset Study
of SWaT and WADI}

\author{
{\hypersetup{urlcolor=black}
\href{https://orcid.org/0000-0003-4071-4596}
{\includegraphics[scale=0.06]{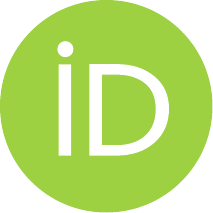}\hspace{1mm}Victor R.~Kebande}}
\thanks{Corresponding author.} \\
Department of Computer Science and Engineering\\
University of Colorado Denver\\
1380 Lawrence Street, Denver, CO 80204, USA\\
\texttt{victor.kebande@ucdenver.edu}
}

\renewcommand{\shorttitle}{\textit{Intelligent Event-Safe CPS Attack Detection and Localization} 2026}

\author{
{\hypersetup{urlcolor=black}
\href{https://orcid.org/0000-0003-4071-4596}
{\includegraphics[scale=0.06]{orcid.pdf}\hspace{1mm}Victor R.~Kebande}}
\thanks{Corresponding author. Email:
\href{mailto:victor.kebande@ucdenver.edu}
{\texttt{victor.kebande@ucdenver.edu}}} \\
Department of Computer Science and Engineering\\
University of Colorado Denver\\
1380 Lawrence Street, Denver, CO 80204, USA\\
\texttt{victor.kebande@ucdenver.edu}
}

\date{}

\usepackage[ruled,vlined]{algorithm2e}
\usepackage{tikz}
\usetikzlibrary{arrows.meta,positioning,shapes.geometric,fit,backgrounds}
\hypersetup{
pdftitle={Intelligent event-safe cyber-physical attack detection and localization in critical water infrastructure: A cross-dataset study of SWaT and WADI},
pdfsubject={Cyber-physical security, critical water infrastructure, attack detection and localization},
pdfauthor={Victor R. Kebande},
pdfkeywords={Critical infrastructure, cyber-physical systems, water security, attack detection, attack localization, SWaT, WADI, explainable artificial intelligence},
colorlinks=true,
linkcolor=blue,
citecolor=blue,
urlcolor=blue,
filecolor=blue,
menucolor=blue,
}

\begin{document}
\begin{center}
\small\itshape
 \emph{Mnauscript Submitted to International Journal of Critical Infrastructure Protection}
\end{center}
\vspace{0.5em}

\maketitle
\begin{abstract}
	Cyberattacks against water infrastructure can manipulate digital controls and produce physical consequences, requiring systems that can both detect attacks and localize their effects. This paper proposes a Cyber-Physical Attack Detection and Localization (CPS-ADL) framework combining an Autoencoder, Isolation Forest, temporal XGBoost, validation-calibrated late fusion ensemble, reconstruction-based component and zone localization, and SHapley Additive exPlanations (SHAP). The CPS-ADL framework has been evaluated on the official SWaT and WADI datasets using chronological, event-safe partitions and validation-selected thresholds. On WADI, late fusion achieved an $F_1$-score of 0.3184, a ROC--AUC of 0.8390, and detected three of four unseen attack events with a median delay of 25s. On SWaT, the autoencoder achieved a ROC--AUC of 0.9121, while Isolation Forest detected five of seven unseen attack events and outperformed the fused model. Among the events detected by the ensemble, reconstruction-based localization achieved a top-5 component hit rate and zone accuracy of 0.6667 on both datasets. The results show that fusion effectiveness depends on infrastructure-specific operating conditions and that reconstruction evidence is more suitable for physical component and zone localization than SHAP feature importance alone.
\end{abstract}

% keywords can be removed

\section{Introduction}\label{sec:introduction}

The recent cyberattack on Minnesota’s water infrastructure demonstrated the immediate operational consequences of compromising digitally connected water systems. A coordinated malicious activity targeted Operational
Technology (OT) at more than 30 community water systems,  Programmable
Logic Controllers (PLCs) and human--machine interfaces used to remotely monitor and
control water operations \cite{mnit2026waterattack}. Water treatment and distribution systems are cyber-physical critical infrastructures whose continuous operation affects public health, economic activity, and societal stability \cite{eliades2024smart}. It has been observed that modern facilities integrate tanks, pipes, pumps, valves, sensors, PLCs, supervisory control and data acquisition (SCADA) platforms, and communication networks \cite{nist80082r3,epa2024waterot}. This integration not only does it improve automation and operational visibility, but it also creates paths through which a cyber adversary can manipulate measurements or control commands and thereby influence a physical process \cite{nist80082r3}.

The central difficulty is that abnormal process measurements do not, by themselves, reveal the cause or location of a potential incident. A detector may recognize that a multivariate observation differs from its training distribution while providing little guidance about whether the deviation concerns a pump, valve, chemical sensor, storage tank, treatment stage, or distribution zone. This limitation is operationally significant. For example,  an alert that cannot be connected to physical equipment increases investigation time and may contribute to alarm fatigue.

Diverse water-sector benchmarks have made controlled evaluation possible. For example, BATtle of the Attack Detection ALgorithms (BATADAL) models attacks against the simulated C-Town distribution network \cite{taormina2018batadal}; Secure Water Treatment (SWaT) records a six-stage physical treatment process \cite{goh2017swat}; and Water Distribution (WADI) represents a larger water-distribution testbed, \cite{ahmed2017wadi}. Previous studies have demonstrated machine-learning and deep-learning detection on these environments, \cite{ramotsoela2019attack,kravchik2018detecting,elnour2020dual}. Nevertheless, comparison is frequently complicated by random observation-level splits, inconsistent attack boundaries, different threshold rules, and evaluation that emphasizes point-wise accuracy while omitting event coverage, delay, and physical localization.

This work develops and evaluates an explainable detection and localization framework under a chronological, event-safe protocol. Complete attacks, rather than individual observations, were assigned to data partitions. The approach combines complementary anomaly and supervised scores but allows dataset-specific validation to determine whether fusion is beneficial. Following detection, per-feature reconstruction evidence ranks components, process-stage aggregation estimates the affected zone, and SHAP values explain the supervised detector.

Therefore, the  contributions of this work can be summarized as follows:

\begin{itemize}
    \item An event-safe evaluation protocol for the official SWaT and WADI datasets.
    \item A hybrid water attack detection framework combining autoencoder, Isolation Forest, temporal XGBoost, and validation-calibrated late fusion.
    \item Explainable component- and zone-level attack localization using reconstruction errors and SHAP.
    \item A comprehensive cross-dataset evaluation showing that fusion effectiveness depends on infrastructure-specific process dynamics.
\end{itemize}

The remainder of this paper is structured as follows.
Section~\ref{sec:background} (Backround) reviews cyber-physical attacks, detection
methods, and localization approaches for water infrastructure.
Section~\ref{sec:system-model} (System Model) presents the system, adversarial
assumptions, and threat model, while Section~\ref{sec:framework} (CPS-ADL framework )
 describes the proposed detection and
localization framework. Section ~\ref{sec:experimental-design} (Experimental design) details
the datasets, label reconciliation, preprocessing, event-safe
partitions, model configurations, and evaluation protocol.
Section~\ref{sec:results} (Results) reports the validation, untouched-test,
ablation, event-level, localization, and explanation results.
Section~\ref{sec:comparison-previous} (Comparative Analysis) compares the proposed framework
with representative previous studies. Section~\ref{sec:discussion} (Discussion)
interprets the findings and discusses their operational implications
and limitations. Finally, Section~\ref{sec:conclusion} (conclusion) concludes the
paper and outlines directions for future research.

\section{Background and Related Work}
\label{sec:background}

\subsection{Cyber-physical attacks on water infrastructure}

An industrial water system couples digital control and communication technologies with continuously evolving physical processes. Sensors measure variables such as water level, pressure, flow rate, conductivity, and chemical concentration, while PLCs process these measurements and execute predefined control logic. SCADA systems provide centralized monitoring and operational control, whereas actuators implement control decisions by changing pump, valve, and dosing-unit states. These components form a closed feedback loop in which changes in one part of the system can propagate across multiple treatment stages or distribution zones \cite{mathur2016swat,nist80082r3}.

An attacker who compromises the cyber-physical control loop may falsify or 
suppress sensor measurements, replay previously recorded values, modify PLC 
logic, manipulate control set points, or issue unauthorized actuator commands 
\cite{teixeira2015secure,govil2017ladder}. Such actions can conceal abnormal 
operating conditions or deliberately force the process into an unsafe state. 
For example, manipulating a tank-level measurement may cause the controller to 
activate or deactivate a pump incorrectly, potentially resulting in overflow, 
underflow, pressure loss, equipment damage, or interruption of the water supply 
\cite{adepu2019wadi}. Similarly, altering water-quality 
measurements or chemical-dosing commands may reduce treatment effectiveness and 
create risks to public safety. These incidents are cyber-physical because they 
are initiated or mediated through computing and communication components, while 
their consequences propagate through the physical process.

Detecting these attacks is challenging because industrial water systems exhibit 
nonlinear dynamics, strong dependencies among process variables, and substantial 
operational variability \cite{goh2017anomaly,kravchik2018detecting}. Maintenance 
activities, set-point changes, sensor drift, equipment degradation, and legitimate 
operating transitions may resemble malicious manipulation and consequently 
generate false alarms. Conversely, slowly developing or stealthy attacks may 
remain within normal point-wise measurement ranges while violating temporal 
patterns or cross-variable relationships \cite{hu2019stealthy}. An effective 
detector must therefore consider not only individual sensor values but also 
their temporal evolution and physical relationships with other sensors and 
actuators \cite{li2019madgan}.

The consequences of an attack may also appear in components other than the one directly manipulated. A compromised valve, for instance, may cause abnormal flow, pressure, and tank-level measurements elsewhere in the process. This physical propagation complicates localization because the variable with the strongest anomaly or predictive contribution may represent an effect of the attack rather than its original target. Effective monitoring must therefore distinguish attack detection from component and process-zone localization. NIST guidance consequently emphasizes continuous technical monitoring together with an understanding of the controlled process, system architecture, operational states, and potential physical consequences \cite{nist80082r3}.

\begin{table}[!htbp]
\centering
\caption{Research on cyber-physical attack detection
and interpretation in water infrastructure.}
\label{tab:water-cps-research}

\footnotesize
\renewcommand{\arraystretch}{1.12}
\setlength{\tabcolsep}{4pt}

\begin{tabularx}{\textwidth}{
    @{}
    >{\raggedright\arraybackslash}p{3.0cm}
    >{\raggedright\arraybackslash}p{1.7cm}
    >{\raggedright\arraybackslash}p{3.4cm}
    >{\raggedright\arraybackslash}X
    @{}
}
\toprule
\textbf{Study} &
\textbf{Dataset} &
\textbf{Principal method} &
\textbf{Primary emphasis} \\
\midrule

Ahmed et al. \cite{ahmed2017wadi}
& WADI
& Physical water-distribution testbed
& Dataset and testbed development for cyber-physical attack research. \\

Goh et al. \cite{goh2017anomaly}
& SWaT
& RNN prediction with CUSUM
& Temporal anomaly detection from multivariate process measurements. \\

Kravchik and Shabtai \cite{kravchik2018detecting}
& SWaT
& One-dimensional CNN
& Deep-learning-based detection of attacks in process sequences. \\

Taormina et al. \cite{taormina2018battle}
& BATADAL
& Detector benchmark
& Scenario-based comparison of detection accuracy and timeliness. \\

Ramotsoela et al. \cite{ramotsoela2019attack}
& BATADAL
& LOF, SOD, and QDA
& Fusion of complementary outlier-detection evidence. \\

Elnour et al. \cite{elnour2020dual}
& SWaT, WADI
& Dual Isolation Forest
& Normal-only detection using raw and PCA-derived representations. \\

Adepu and Mathur \cite{adepu2021distributed}
& SWaT
& Distributed process invariants
& Process-aware detection of stealthy and coordinated attacks. \\

Xu et al. \cite{xu2024deepint}
& SWaT, WADI
& DeepINT
& Interpretation of feature importance and component interactions. \\

Hussain et al. \cite{hussain2026piwad}
& SWaT, WADI, BATADAL
& Physics-informed temporal AE fusion
& Physics-informed detection, robustness analysis, and edge deployment. \\

\bottomrule
\end{tabularx}
\end{table}

\begin{comment}

\begin{table}[!htbp]
\centering
\caption{Representative studies on cyber-physical attack detection in water infrastructure.}
\label{tab:water-cps-research}

\footnotesize
\renewcommand{\arraystretch}{1.15}
\setlength{\tabcolsep}{5pt}

\begin{tabularx}{\textwidth}{
    @{}
    >{\raggedright\arraybackslash}p{3.2cm}
    >{\raggedright\arraybackslash}p{3.4cm}
    >{\raggedright\arraybackslash}X
    @{}
}
\toprule
\textbf{Study} &
\textbf{System or dataset} &
\textbf{Research focus} \\
\midrule

\cite{ahmed2017wadi}
& WADI
& Secure water-distribution testbed development. \\

\cite{goh2017anomaly}
& SWaT
& Recurrent-neural-network anomaly detection. \\

\cite{kravchik2018detecting}
& SWaT
& Convolutional-neural-network attack detection. \\

\cite{taormina2018battle}
& BATADAL
& Comparative evaluation of water-network attack detectors. \\

\cite{ramotsoela2019attack}
& Water-distribution system
& Machine-learning-based attack detection. \\

\cite{elnour2020dual}
& SWaT and WADI
& Dual-Isolation-Forest anomaly detection. \\

\cite{nist80082r3}
& Operational technology
& Process-aware security monitoring and protection guidance. \\

\bottomrule
\end{tabularx}
\end{table}

\end{comment}

\subsection{Attack detection and localization}

BATADAL introduced a competition-oriented benchmark for water-distribution attack detection and compared statistical and machine-learning methods under scenario-based scoring \cite{taormina2018battle}. Ramotsoela et al. demonstrated the value of combining complementary outlier detectors for water-distribution attack detection \cite{ramotsoela2019attack}. Evaluation was subsequently extended to the physical SWaT and WADI testbeds. Goh et al. applied recurrent neural networks to SWaT \cite{goh2017anomaly}, while Kravchik and Shabtai used convolutional neural networks to model multivariate industrial-control sequences \cite{kravchik2018detecting}. Dual Isolation Forests were later used to learn complementary representations of normal cyber-physical behavior \cite{elnour2020dual}. Process-aware and interpretable approaches have also emerged, for example, distributed invariant-based detection \cite{adepu2021distributed}, component-relationship interpretation through DeepINT \cite{xu2024deepint}, and the physics-informed PIWAD framework \cite{hussain2026piwad}.

Table~\ref{tab:water-cps-research} summarizes representative studies on 
cyber-physical attack detection in water infrastructure, like their 
evaluation systems and principal research focus. The aforementioned studies establish the feasibility of data-driven monitoring, but reported values are not automatically comparable. Random splits can place observations from the same attack in both training and testing, and a detector may achieve high point-wise scores by learning a long event while failing to generalize to new attack mechanisms. Event-safe temporal evaluation provides a stricter test because the final partition contains later, unseen attack scenarios.

Localization may be defined at several granularities, like checking an affected
measurement, physical component, process stage, or operational zone. Previous
studies have used process invariants, graph dependencies, and component
interactions to associate anomalies with affected system elements
\cite{adepu2021distributed,zhao2024graph,xu2024deepint,lin2025multilevel}.
However, a manipulated tag need not exhibit the largest deviation because
physical propagation can affect correlated or downstream variables. This
study therefore distinguishes localization evidence from model explanation.
Reconstruction error measures how poorly a feature conforms to learned normal
behavior and is used for localization. SHAP decomposes the supervised model
output into feature contributions by \cite{lundberg2017unified} and explains why
the classifier assigned a high score; it is not treated as proof of the
directly attacked component.

\subsection{Research Gap}
\label{subsec:research-gap}

Existing studies demonstrate the effectiveness of statistical, machine-learning, and deep-learning methods for detecting attacks in water infrastructure \cite{taormina2018battle,goh2017anomaly,kravchik2018detecting,elnour2020dual}. However, many evaluations rely on observation-level or random data splits, which may distribute samples from the same attack event across training and testing sets. Moreover, most approaches emphasize point-wise detection performance while providing limited evidence about unseen-event coverage, detection delay, and the physical location of an attack.

A further gap concerns the distinction between model explanation and physical localization. Features that influence a detector's prediction do not necessarily identify the compromised component because attack effects can propagate through interconnected processes. Although SHAP can explain feature contributions to a prediction according to \cite{lundberg2017unified}, such contributions are not necessarily evidence of the directly compromised component. Consequently, there remains a need for an event-safe framework that combines complementary detectors, evaluates generalization across distinct water infrastructures, and separately supports attack detection, component and zone localization, and explainable decision evidence. Table~\ref{tab:notation} summarizes the principal notation used in the
system model and the proposed framework.

\begin{table}[!htbp]
\centering
\caption{Principal Notations}
\label{tab:notation}
\footnotesize
\renewcommand{\arraystretch}{1.12}
\setlength{\tabcolsep}{5pt}

\begin{tabularx}{\textwidth}{
    @{}
    >{\centering\arraybackslash}p{2.5cm}
    >{\raggedright\arraybackslash}X
    @{}
}
\toprule
\textbf{Notation} & \textbf{Description} \\
\midrule

$t$
& Observation time index. \\

$d$
& Number of process variables in an observation. \\

$\mathbf{x}_t \in \mathbb{R}^{d}$
& Process observation at time $t$, for example, sensor measurements,
actuator states, set points, and controller outputs. \\

$\mathbf{u}_t$
& Control actions applied to the physical process at time $t$. \\

$\widetilde{x}_{t,i}$
& Value of process variable $i$ received after a possible adversarial
modification. \\

$a_{t,i}$
& Adversarial modification applied to process variable $i$. \\

$\widehat{\mathbf{x}}_t$
& Autoencoder reconstruction of observation $\mathbf{x}_t$. \\

$D_N$
& Normal-reference data used to train the normal-only detectors. \\

$D_{\mathrm{Tr}},D_{\mathrm{V}},D_{\mathrm{T}}$
& Event-safe training, validation, and untouched-test partitions. \\

$s_{\mathrm{AE}}(t)$
& Autoencoder reconstruction-error score at time $t$. \\

$s_{\mathrm{IF}}(t)$
& Isolation Forest anomaly score at time $t$. \\

$s_{\mathrm{XGB}}(t)$
& Temporal XGBoost attack-probability score at time $t$. \\

$\mathbf{z}_t$
& Causal temporal feature vector containing current values, first
differences, rolling means, and rolling standard deviations. \\

$\widetilde{s}_{m}(t)$
& Empirical percentile-rank score of detector $m$, where
$m\in\{\mathrm{AE},\mathrm{IF},\mathrm{XGB}\}$. \\

$w_m$
& Validation-selected fusion weight assigned to detector $m$. \\

$s_{\mathrm{F}}(t)$
& Validation-calibrated late-fusion score at time $t$. \\

$\alpha$
& Maximum permitted validation false-positive rate, set to $0.01$. \\

$\tau^{*}$
& Validation-selected and subsequently frozen decision threshold. \\

$\widehat{y}_t$
& Predicted label at time $t$, where 1 denotes an attack and 0 denotes
normal operation. \\

$\delta_e$
& Detection delay for attack event $e$. \\

$r_{t,j}$
& Normalized excess reconstruction error of variable $j$ at time $t$. \\

$R_z(e)$
& Aggregate localization evidence for process zone $z$ during event $e$. \\

$\phi_{t,k}$
& SHAP contribution of temporal feature $k$ at time $t$. \\

\bottomrule
\end{tabularx}
\end{table}

\section{System and Threat Model}
\label{sec:system-model}

\subsection{Cyber-Physical Water-System Architecture}
\label{subsec:water-architecture}

A Cyber-Physical Water System (CPWS) integrates physical equipment with networked monitoring and control. Sensors measure variables such as
water level, flow, pressure, and water quality. These measurements are
transmitted to PLCs and SCADA systems, which execute control logic and
issue commands to pumps, valves, and dosing units. The resulting
physical changes are measured again, forming a closed feedback loop
\cite{mathur2016swat,nist80082r3}. At time \(t\), the monitored system is represented by

\begin{equation}
\mathbf{x}_{t}
=
[x_{t,1},x_{t,2},\ldots,x_{t,d}]^{\top}
\in\mathbb{R}^{d},
\label{eq:observation-vector}
\end{equation}

where the variables include sensor measurements, actuator states, set points, and controller outputs. The CPWS dynamics can be expressed generally as

\begin{equation}
\mathbf{x}_{t}
=
f(\mathbf{x}_{t-1},\mathbf{u}_{t-1})
+
\boldsymbol{\epsilon}_{t},
\label{eq:system-dynamics}
\end{equation}

where \(\mathbf{u}_{t-1}\) denotes the control actions and
\(\boldsymbol{\epsilon}_{t}\) represents measurement noise and process
disturbances. The function \(f(\cdot)\) is not explicitly specified;
instead, the existing  models learn normal spatial and temporal
relationships directly from process telemetry.

\begin{figure}[!htbp]
    \centering
    \includegraphics[
        width=0.96\textwidth,
        keepaspectratio
    ]{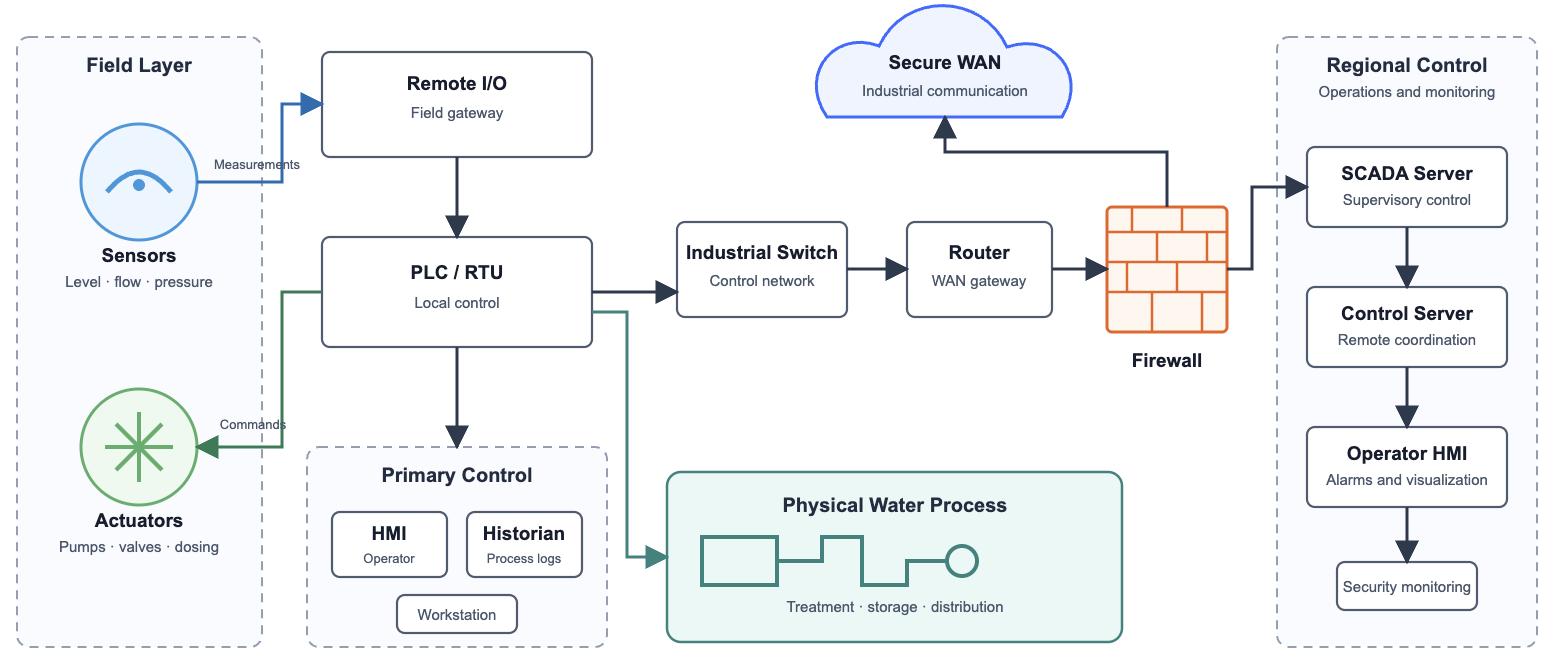}
    \caption{Cyber-physical water-system analysis architecture.}
    \label{fig:water-system-architecture}
\end{figure}

SWaT represents a six-stage water-treatment process according to 
\cite{mathur2016swat}, whereas WADI represents a larger
water-distribution system \cite{ahmed2017wadi}. In both environments,
an attack against a sensor, controller, or actuator may affect several
interconnected variables. This physical propagation motivates the
combined detection of attacks and localization of their effects at the
component and process-zone levels. Figure~\ref{fig:water-system-architecture} illustrates this interaction
among the physical process, field devices, local controllers, and
supervisory monitoring infrastructure.

\subsection{Adversarial Assumptions}
\label{subsec:adversarial-assumptions}

The adversary model  of the CPWS assumes and considers integrity and availability attacks
against the cyber-physical water system. The adversary may compromise
one or more sensors, actuators, PLCs, engineering workstations, or
communication links, but does not control the entire infrastructure.
The attacker possesses sufficient knowledge of the targeted process
variables and their operational roles, while the monitoring and
analysis environment is assumed to remain trusted
\cite{teixeira2015secure,nist80082r3}.

Integrity attacks modify information exchanged within the control
loop. These attacks could be false-data injection, measurement
suppression, replay of previously recorded values, and unauthorized
modification of actuator commands or PLC parameters. A compromised
measurement can be represented as

\begin{equation}
    \widetilde{x}_{t,i}=x_{t,i}+a_{t,i},
    \label{eq:integrity-attack}
\end{equation}

where \(x_{t,i}\) is the legitimate value of process variable \(i\) at
time \(t\), \(\widetilde{x}_{t,i}\) is the value received by the
monitoring system, and \(a_{t,i}\) is the adversarial modification.
When \(a_{t,i}=0\), the measurement remains unchanged. A replay attack
is a special case in which the current measurement is replaced by a
previously recorded value.

Availability attacks prevent monitoring or control information from
being received at the expected time. The adversary may drop or delay
communications, disrupt a communication channel, or disable a sensor,
PLC, or actuator. The availability of variable \(i\) can be represented
by

\begin{equation}
x^{\mathrm{obs}}_{t,i} =
\begin{cases}
x_{t,i}, & \text{if the measurement is available},\\
\varnothing, & \text{if the measurement is blocked or lost},
\end{cases}
\label{eq:availability-attack}
\end{equation}

where \(z_{t,i}\) is the value observed by the monitoring system and
\(\varnothing\) denotes an unavailable observation. Availability
attacks may interrupt monitoring, delay control commands, or reduce
operator visibility of the physical process. The experimental
evaluation is limited to documented SWaT and WADI attacks that produce
observable effects in the recorded process telemetry; communication
attacks without measurable process effects are outside the evaluation
scope.

\subsubsection{Adversarial objective}

The adversarial objective of the CPWS can be formalized through a
cyber-physical detection-evasion (CPDE) game between a challenger
\(\mathcal{C}\) and an adversary \(\mathcal{A}\). The challenger
initializes the monitored water process and freezes the detector
\(\mathcal{D}\), for example, its preprocessing parameters, fusion weights,
and decision threshold. The adversary then manipulates one or more
permitted process or control variables and submits the resulting
observation sequence. The adversary wins when the manipulation produces
an observable cyber-physical effect while remaining below the detector's
alert threshold as is shown in Figure~\ref{fig:cp-detection-evasion-game}.

\begin{figure}[H]
\centering
\setlength{\fboxsep}{8pt}
\renewcommand{\arraystretch}{1.15}

\fbox{%
\begin{minipage}{0.92\textwidth}
\small
\textbf{Game \(\mathrm{CPDE}_{\mathcal{D}}^{\mathcal{A}}\)}

\vspace{2mm}

\begin{tabular}{
    >{\raggedright\arraybackslash}p{0.44\textwidth}
    >{\raggedright\arraybackslash}p{0.44\textwidth}
}
\textbf{procedure Initialize} &
\textbf{procedure Finalize}
\((\widetilde{\mathbf{x}}_{1:T},e)\) \\

Freeze detector
\(\mathcal{D}=(\mathcal{M},\mathbf{w}^{*},\tau^{*})\) &
If \(e\) is outside the permitted attack model, return false \\

Initialize the monitored process \(\mathcal{P}\) &
If \(\mathrm{Impact}(e)=0\), return false \\

Provide the permitted process interface to \(\mathcal{A}\) &
If
\(\max_{t\in e}s_{\mathrm{F}}(t)\geq\tau^{*}\),
return false \\

Return the process interface &
Return true \\
\end{tabular}
\end{minipage}%
}

\caption{ The adversary succeeds
when an in-scope manipulation produces an observable physical effect
without generating an attack alert.}
\label{fig:cp-detection-evasion-game}
\end{figure}

Figure~\ref{fig:cp-detection-evasion-game} formalizes the interaction between the adversary and the frozen detection framework. The adversary succeeds when an attack within the permitted threat model produces a measurable physical impact while all fused anomaly scores remain below the frozen decision threshold throughout the attack interval. This formulation distinguishes a successful cyber-physical attack from manipulations that either produce no physical consequence or are detected by the framework.

\subsubsection{Detection-Evasion Advantage}
The detection-evasion advantage of \(\mathcal{A}\) against the frozen
detector \(\mathcal{D}\) is defined as

\begin{equation}
\operatorname{Adv}_{\mathcal{D}}^{\mathrm{CPDE}}(\mathcal{A})
=
\Pr\!\left[
\mathrm{CPDE}_{\mathcal{D}}^{\mathcal{A}}
\Rightarrow \mathrm{true}
\right].
\label{eq:cpde-advantage}
\end{equation}

From Figure~\ref{fig:cp-detection-evasion-game} \(\mathrm{Impact}(e)=1\) indicates that attack event \(e\)
produces an observable effect in the physical process, while
\(s_{\mathrm{F}}(t)\) is the fused anomaly score at time \(t\).
The adversary therefore succeeds only when an in-scope attack affects
the process but every observation within the event remains below the
frozen threshold \(\tau^{*}\). In the present evaluation, this game is
instantiated using the documented SWaT and WADI attack scenarios rather
than an adaptive adversary with direct access to the detector.

\begin{figure}[H]
    \centering
    \includegraphics[
        width=0.90\textwidth,
        keepaspectratio
    ]{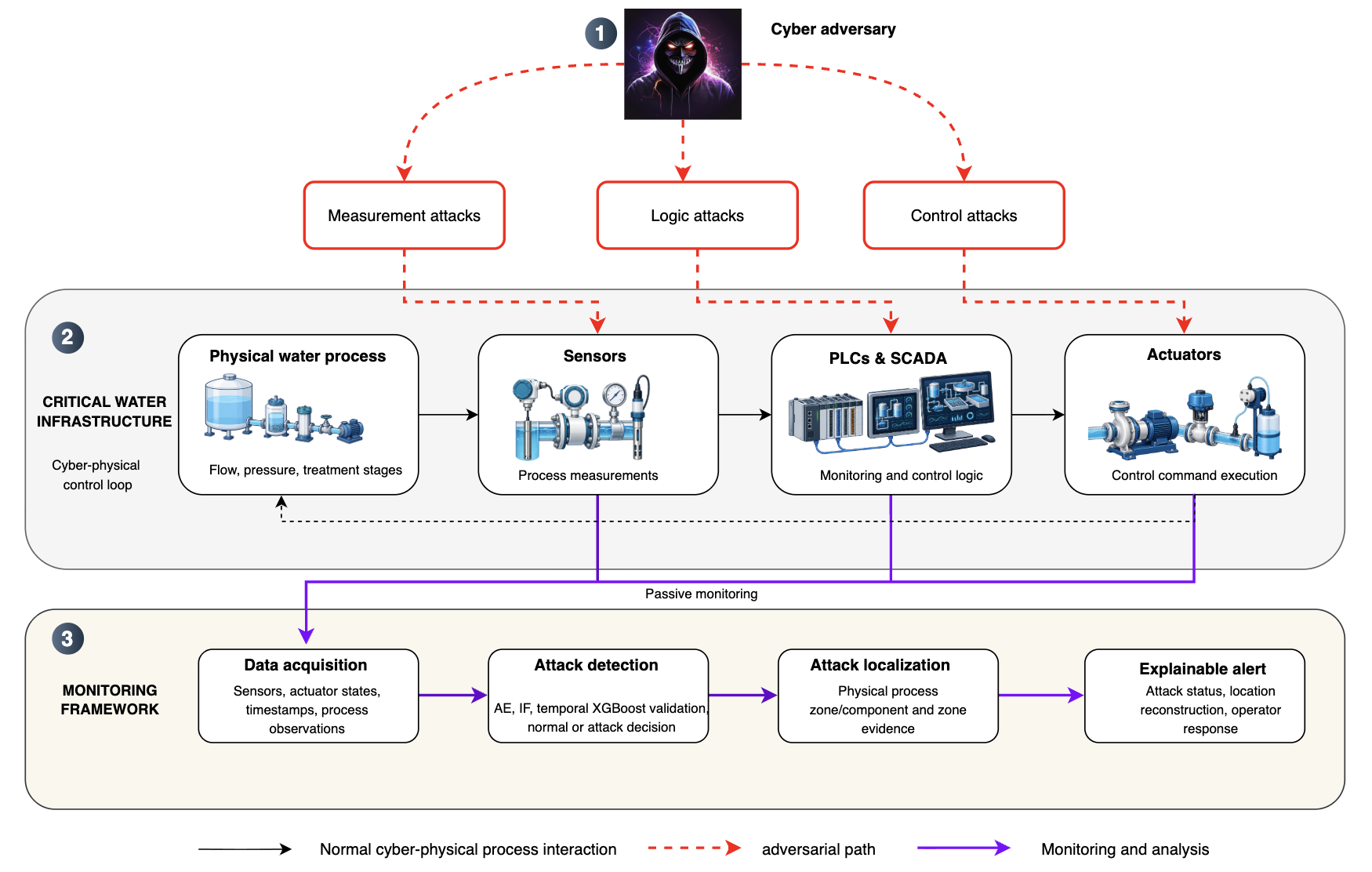}
    \caption{Cyber-physical threat model and monitoring architecture for
    critical water infrastructure.}
    \label{fig:cyber_physical_threat_model}
\end{figure}

\subsection{Threat Model and Attack Scenarios}
\label{sec:threat-model}

Figure~\ref{fig:cyber_physical_threat_model} illustrates the threat
model considered in this study through three connected layers labeled 1 to 3. Label~1
represents the cyber adversary and the measurement, logic, and control
attack paths. Label~2 represents the critical water infrastructure,
where sensors measure physical variables such as water level, flow,
pressure, and quality. These measurements are transmitted to PLCs and
the SCADA system, where control decisions are generated. The resulting
commands are delivered to actuators, for example, pumps, valves, and
chemical-dosing units, which modify the physical water process.

An adversary may interfere with this control loop at several points.
Measurement attacks manipulate, suppress, or replay sensor readings
before they reach the controller. Logic attacks modify PLC logic,
SCADA parameters, or control set points. Control attacks issue
unauthorized commands or alter the operational states of pumps, valves,
and dosing units. Communication attacks may also delay, block, or
interrupt the exchange of measurements and commands.

These attacks can create incorrect process views, conceal unsafe
conditions, disrupt water treatment or distribution, and cause
undesirable physical effects such as tank overflow, insufficient flow,
abnormal pressure, or incorrect chemical concentration. An attack may
affect a single component or propagate across multiple components and
operational zones through the physical dependencies of the water
system.

Label~3 represents the monitoring framework, which passively observes
process measurements and actuator states without interfering with the
underlying control operation. The collected observations are analyzed
to detect attacks, identify the components or zones in which their
effects are concentrated, and generate explainable alerts supported by
localization and model evidence.

\section{Proposed Intelligent CPS Attack Detection and Localization (CPS-ADL) Framework}\label{sec:framework}

%\subsection{Framework Overview}

\begin{figure}[!t]
    \centering
    \includegraphics[
        width=\textwidth,
        keepaspectratio
    ]{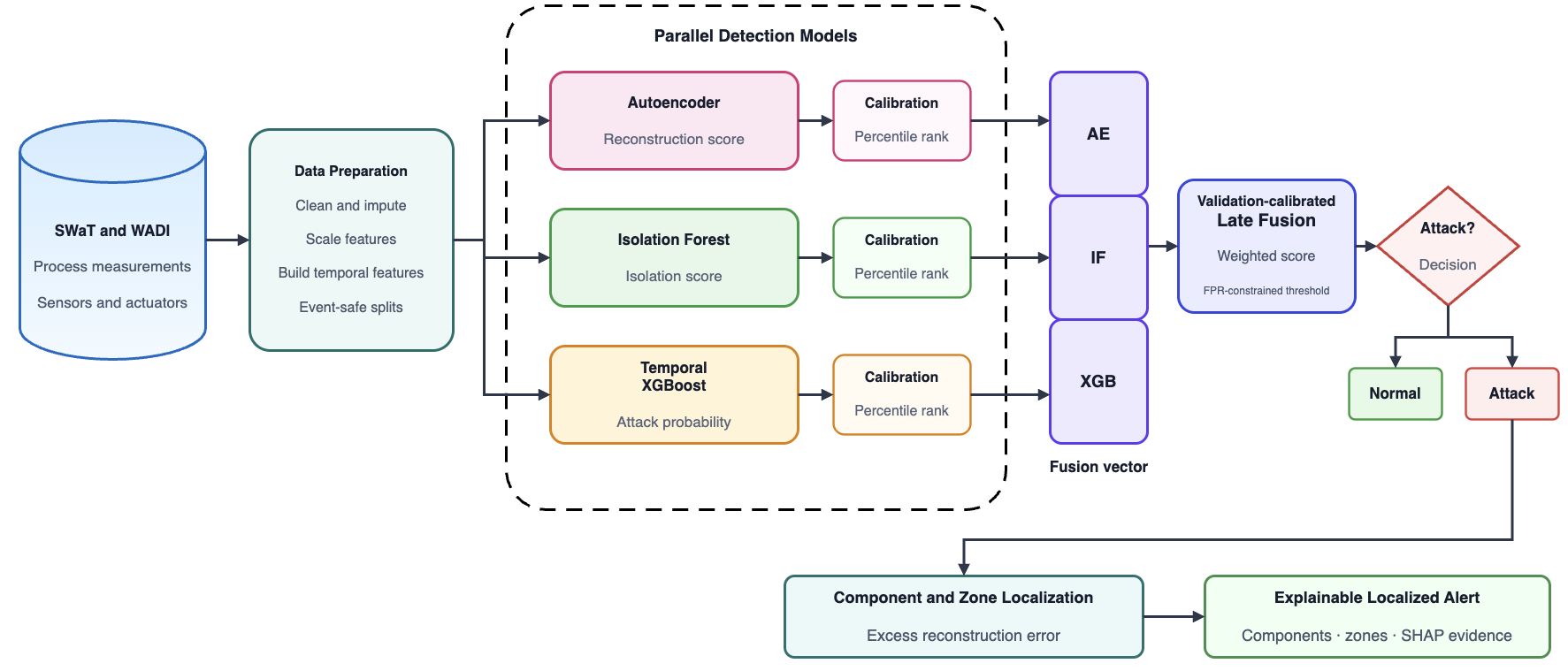}
    \caption{Overview of the proposed cyber-physical attack detection and localization (CPS-ADL)  framework.}
    \label{fig:proposed-framework}
\end{figure}

This section gives a discussion on the proposed  Intelligent Attack Detection and Localization (CPS-ADL) framework in critical water infrastructure  as shown in  Figure~\ref{fig:proposed-framework}.  Process measurements and actuator states from SWaT and WADI undergo cleaning, imputation, normal-reference scaling, temporal feature construction, and event-safe partitioning.

The CPS-ADL framework applies three complementary detectors in parallel. The Autoencoder (AE) and Isolation Forest (IF) model normal system behavior, while temporal XGBoost learns attack patterns from current and historical process features. Their outputs are converted to percentile ranks and combined through validation-calibrated late fusion ensemble. The validation-calibrated late-fusion stage assigns weights to the
normalized detector scores and selects an False Positive Rate (FPR)-constrained decision
threshold without using test data. The fused score is then compared with a validation-selected threshold to classify each observation as normal or malicious.

For a detected attack, excess reconstruction error ranks the affected components and aggregates their evidence into process zones. SHAP values provide complementary explanations of the temporal XGBoost decision. The resulting alert identifies the attack decision, likely affected components, predicted zone, and supporting evidence.

\subsection{Normal-only anomaly models}

Two complementary anomaly detectors are trained exclusively on normal-reference data. This enables the CPS-ADL framework to learn legitimate operating behavior without requiring attack labels. The autoencoder captures nonlinear relationships among process variables, whereas Isolation Forest identifies observations that are unusually easy to separate from the normal data distribution.

\subsubsection{Autoencoder}

The autoencoder consists of an encoder \(f_{\theta}(\cdot)\) that maps
an input observation \(\mathbf{x}_t \in \mathbb{R}^{d}\) into a
lower-dimensional representation and a decoder \(g_{\phi}(\cdot)\)
that reconstructs the original input:

\begin{equation}
\widehat{\mathbf{x}}_t =
g_{\phi}\!\left(f_{\theta}(\mathbf{x}_t)\right).
\label{eq:ae-reconstruction}
\end{equation}

Dataset-specific encoder and decoder dimensions are used to accommodate
the different numbers of process variables in SWaT and WADI. ReLU
activation is applied to the hidden layers, while the output layer is
linear. Each model is trained on normal-reference observations by
minimizing the mean squared reconstruction error. The resulting
observation-level anomaly score is

\begin{equation}
s_{\mathrm{AE}}(t)=
\frac{1}{d}
\sum_{j=1}^{d}
\left(x_{t,j}-\widehat{x}_{t,j}\right)^2,
\label{eq:ae-score}
\end{equation}

where \(d\) denotes the number of process variables. A high
reconstruction error indicates that the observation does not conform
well to the normal operating relationships learned by the model.

\subsubsection{Isolation Forest}

Isolation Forest provides a second normal-only anomaly score by recursively partitioning the feature space using randomly selected variables and split points \cite{liu2008isolation}. Anomalous observations generally require fewer partitions to isolate than observations belonging to dense regions of normal operation. The anomaly score is expressed as

\begin{equation}
s_{\mathrm{IF}}(t)
=
2^{-\frac{E[h(\mathbf{x}_t)]}{c(n)}},
\label{eq:if-score}
\end{equation}

where $E[h(\mathbf{x}_t)]$ is the expected path length of observation $\mathbf{x}_t$, $n$ is the reference-sample size, and $c(n)$ is the average path-length normalization factor. Higher values of $s_{\mathrm{IF}}(t)$ indicate greater abnormality. While the autoencoder evaluates reconstruction consistency, Isolation Forest captures distributional isolation, providing complementary evidence of abnormal process behavior.

\subsection{Temporal XGBoost Detection}

The supervised detector incorporates short-term process dynamics that may not be apparent from individual observations. For each process variable $x_{t,j}$, the framework constructs its current standardized value, first difference, rolling mean, and rolling standard deviation:

\begin{equation}
\mathbf{z}_{t,j}
=
\left[
x_{t,j},
\Delta x_{t,j},
\mu_{t,j}^{(w)},
\sigma_{t,j}^{(w)}
\right],
\label{eq:temporal-features}
\end{equation}

where $\Delta x_{t,j}=x_{t,j}-x_{t-1,j}$, and $\mu_{t,j}^{(w)}$ and $\sigma_{t,j}^{(w)}$ are calculated using a causal window of $w=10$ observations. Concatenating these values for all variables produces a $4d$-dimensional temporal representation. The resulting features are supplied to XGBoost, which combines sequentially constructed decision trees to estimate the probability of an attack \cite{chen2016xgboost}. The detector output is

\begin{equation}
s_{\mathrm{XGB}}(t)
=
P\!\left(y_t=1 \mid \mathbf{z}_t\right),
\label{eq:xgb-score}
\end{equation}

where $y_t=1$ represents an attack observation. Only current and preceding measurements are used when constructing temporal features, preventing future-information leakage. Class imbalance is addressed by weighting attack observations according to the ratio of normal to attack-labeled samples in the training partition.

\subsection{Score Calibration and Late Fusion}

The three detectors produce scores with different ranges and statistical interpretations. Before fusion, each score is converted into an empirical percentile rank as is shown in Figure~\ref{fig:proposed-framework}:

\begin{equation}
\widetilde{s}_{m}(t)
=
\frac{1}{N_m}
\sum_{i=1}^{N_m}
\mathbb{I}
\left[
s_m(i)\leq s_m(t)
\right],
\label{eq:percentile-calibration}
\end{equation}

where $m\in\{\mathrm{AE},\mathrm{IF},\mathrm{XGB}\}$, $N_m$ is the number of reference scores, and $\mathbb{I}[\cdot]$ is the indicator function. Autoencoder and Isolation Forest scores are calibrated against normal-reference scores, while XGBoost probabilities are calibrated against normal scores from the supervised training partition. The calibrated scores are combined through weighted late fusion:

\begin{equation}
s_{\mathrm{F}}(t)
=
w_{\mathrm{AE}}\widetilde{s}_{\mathrm{AE}}(t)
+
w_{\mathrm{IF}}\widetilde{s}_{\mathrm{IF}}(t)
+
w_{\mathrm{XGB}}\widetilde{s}_{\mathrm{XGB}}(t),
\label{eq:fusion-score}
\end{equation}

subject to

\begin{equation}
w_{\mathrm{AE}}+w_{\mathrm{IF}}+w_{\mathrm{XGB}}=1,
\qquad
w_m\geq 0.
\end{equation}

Candidate weight combinations are evaluated exclusively on the validation partition. The combination that maximizes validation PR--AUC is selected independently for each dataset and frozen before final test evaluation. This procedure allows the contribution of each detector to reflect dataset-specific operating behavior.

\subsection{Attack Decision and Event Identification}

For each detector, a decision threshold is selected using validation data. Among the thresholds satisfying a predefined FPR constraint $\alpha=0.01$, the framework selects the threshold that provides the greatest validation recall:

\begin{equation}
\tau^{*}
=
\underset{\tau:\,\mathrm{FPR}(\tau)\leq\alpha}
{\arg\max}
\;
\mathrm{Recall}(\tau).
\label{eq:threshold-selection}
\end{equation}

Ties are resolved in favor of the threshold with the lower false-positive rate. After selection, the threshold is frozen and applied once to the untouched test partition:

\begin{equation}
\widehat{y}_t
=
\begin{cases}
1, & s_{\mathrm{F}}(t)\geq\tau^{*},\\
0, & s_{\mathrm{F}}(t)<\tau^{*}.
\end{cases}
\label{eq:attack-decision}
\end{equation}

An official attack event is considered detected when at least one observation within its documented interval is classified as malicious. For a detected event $e$, detection delay is calculated as

\begin{equation}
\delta_e
=
t^{\mathrm{alert}}_e-t^{\mathrm{start}}_e,
\label{eq:detection-delay}
\end{equation}

where $t^{\mathrm{start}}_e$ is the documented event start time and $t^{\mathrm{alert}}_e$ is the time of the first alert within that interval. Delay is reported only for detected events.

\subsection{Component and Zone Localization}

Localization is performed for events detected by the proposed CPS-ADL framework. For each process variable $j$, the squared autoencoder reconstruction error is normalized using its normal-reference median and interquartile range:

\begin{equation}
r_{t,j}
=
\max
\left(
0,
\frac{
\left(x_{t,j}-\widehat{x}_{t,j}\right)^2
-
\operatorname{median}(e_j)
}{
\operatorname{IQR}(e_j)+\epsilon
}
\right),
\label{eq:excess-reconstruction}
\end{equation}

where $e_j$ denotes the reconstruction-error distribution of variable $j$ under normal operation, and $\epsilon$ prevents division by zero. This normalization reduces the influence of variables that naturally exhibit larger reconstruction errors.

For each detected event, $r_{t,j}$ is averaged across the observations that generate alerts. Variables are then ranked according to their mean excess reconstruction error and mapped to their corresponding physical components. Localization performance is evaluated using top-1, top-3, and top-5 component hit rates, together with true-component recall at rank five. To obtain zone-level localization, component evidence is aggregated according to the process stage or distribution zone to which each variable belongs:

\begin{equation}
R_z(e)
=
\sum_{j\in\mathcal{Z}_z}
\overline{r}_{e,j},
\label{eq:zone-score}
\end{equation}

where $\mathcal{Z}_z$ is the set of variables associated with zone $z$, and $\overline{r}_{e,j}$ is the mean excess reconstruction error for event $e$. The zone with the largest aggregate evidence is reported as the predicted affected zone.

\subsection{Explainable alert Generation}

SHapley Additive exPlanations (SHAP) are used to explain the predictions produced by temporal XGBoost \cite{lundberg2017unified}. For each observation, SHAP decomposes the model output into feature-level contributions given by:

\begin{equation}
f(\mathbf{z}_t)
=
\phi_0
+
\sum_{k=1}^{4d}\phi_{t,k},
\label{eq:shap-decomposition}
\end{equation}

where $\phi_0$ is the expected model output and $\phi_{t,k}$ represents the contribution of temporal feature $k$. Contributions from the current value, first difference, rolling mean, and rolling standard deviation are aggregated back to their original process variable.

The CPS-ADL framework deliberately separates detector explanation from physical localization. SHAP identifies the variables that influenced the supervised prediction, whereas excess reconstruction error identifies where abnormal physical behavior is concentrated. Because attack effects can propagate through interconnected processes, a highly influential SHAP feature is not necessarily the component directly manipulated by the adversary. The final alert therefore reports the attack decision, detected event, ranked components, predicted zone, and SHAP-based supporting evidence as distinct outputs, as is shown in Algorithm~\ref{alg:late-fusion-framework}.

%\subsection{Framework Algorithm}

%Algorithm~\ref{alg:late-fusion-framework} summarizes the complete detection and localization procedure. Model fitting, score calibration, fusion-weight selection, and threshold selection are completed using only the normal-reference, training, and validation partitions. The frozen configuration is subsequently applied to the untouched test partition.

\begin{algorithm}[t]
\footnotesize
\DontPrintSemicolon
\LinesNumbered
\SetAlgoVlined
\SetAlgoNoEnd
\SetNlSty{algonumberstyle}{}{\,}
\SetAlgoNlRelativeSize{-1}

\caption{CPS-ADL framework}
\label{alg:late-fusion-framework}

\KwIn{Normal data \(D_N\); event-safe partitions
\(D_{\mathrm{Tr}}, D_{\mathrm{V}}, D_{\mathrm{T}}\);
candidate weights \(\mathcal{W}\); FPR limit \(\alpha\).}

\KwOut{Predictions, event detections, delays, localization rankings,
and explanation evidence.}

\BlankLine
\textbf{Stage 1: Data Preparation}\;
Clean and impute process variables using training-derived information\;
Fit the scaler on \(D_N\) and transform all partitions\;
Construct causal temporal features within each partition\;

\BlankLine
\textbf{Stage 2: Detector Training}\;
Train \(M_{\mathrm{AE}}\) and \(M_{\mathrm{IF}}\) on \(D_N\)\;
Train \(M_{\mathrm{XGB}}\) on \(D_{\mathrm{Tr}}\)\;
Generate validation scores for all three detectors\;
Convert detector scores to empirical percentile ranks\;

\BlankLine
\textbf{Stage 3: Validation-Based Calibration}\;
\ForEach{\(\mathbf{w}\in\mathcal{W}\)}{
    Compute the fused validation score using
    Equation~\eqref{eq:fusion-score}\;
    Evaluate validation PR--AUC\;
}
Select \(\mathbf{w}^{*}\) with the highest validation PR--AUC\;
Select threshold \(\tau^{*}\) subject to
\(\mathrm{FPR}\leq\alpha\)\;
Freeze preprocessing, models, \(\mathbf{w}^{*}\), and \(\tau^{*}\)\;

\BlankLine
\textbf{Stage 4: Untouched-Test Evaluation}\;
Generate and calibrate detector scores for \(D_{\mathrm{T}}\)\;
Compute fused test scores using \(\mathbf{w}^{*}\)\;

\ForEach{test observation \(t\)}{
    \eIf{\(s_{\mathrm{F}}(t)\geq\tau^{*}\)}{
        \(\widehat{y}_{t}\leftarrow 1\)\;
    }{
        \(\widehat{y}_{t}\leftarrow 0\)\;
    }
}
Identify detected events and calculate detection delays\;

\BlankLine
\textbf{Stage 5: Localization and Explanation}\;
\ForEach{detected event \(e\)}{
    Calculate excess reconstruction errors\;
    Rank affected variables and physical components\;
    Aggregate component evidence into process zones\;
    Calculate SHAP-based detector evidence\;
    Generate an explainable localized alert\;
}

\BlankLine
\Return{Predictions, events, delays, localization, and explanations}\;

\end{algorithm}

\section{Experimental Design}
\label{sec:experimental-design}

%\subsection{Research Questions}

\begin{figure*}[!htbp]
    \centering
    \includegraphics[
        width=0.75\textwidth,
        keepaspectratio
    ]{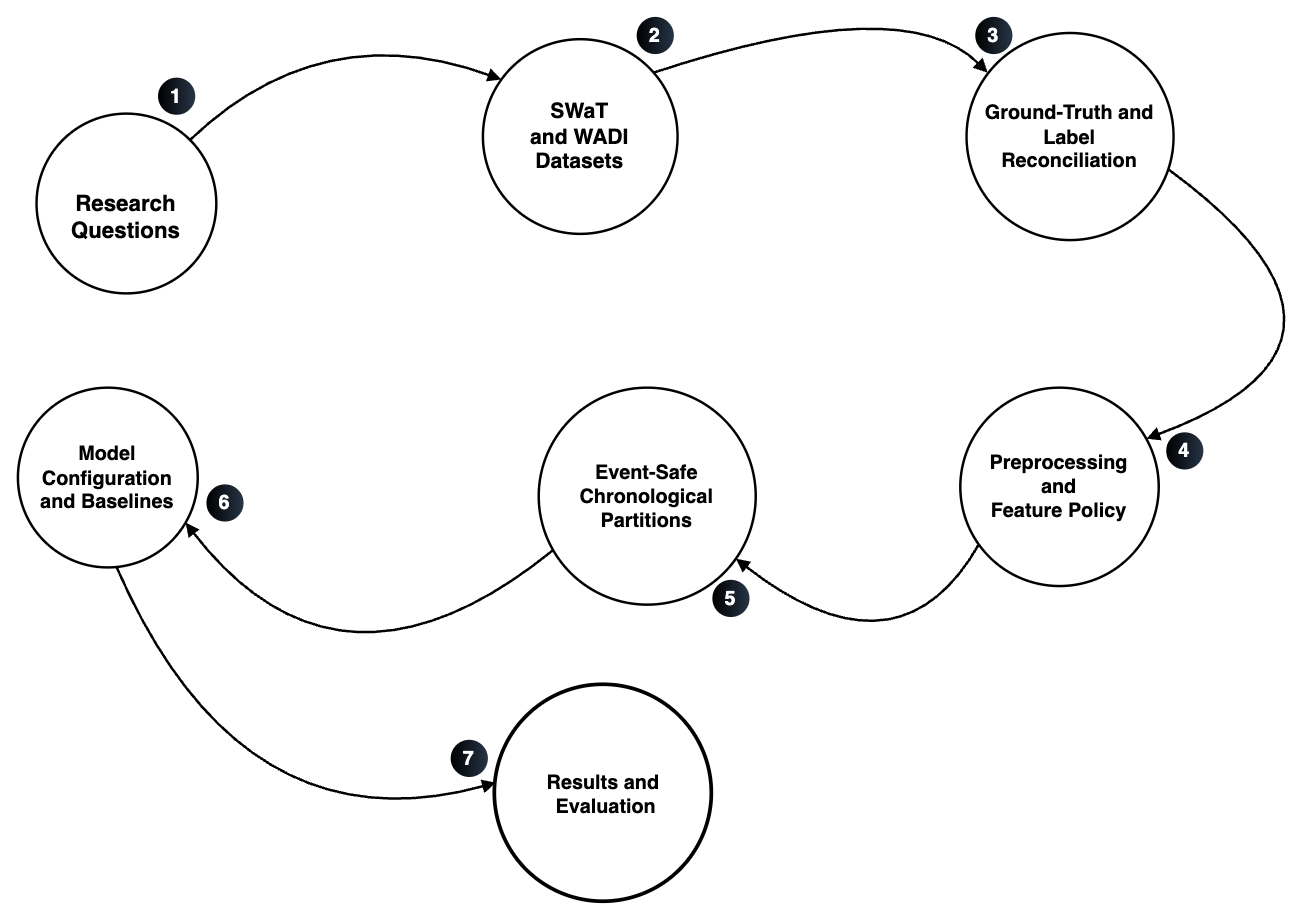}
    \caption{Experimental design workflow for evaluating cyber-physical attack detection and localization on the SWaT and WADI datasets.}
    \label{fig:experimental-design-workflow}
\end{figure*}

The experimental evaluation investigates the effectiveness of individual 
detectors and validation-calibrated late fusion for identifying cyber-physical 
attacks in chronologically later observations. It considers observation-level 
detection performance, coverage of previously unseen attack events, detection 
delay, and localization of attack effects to physical components and process 
zones. The evaluation also examines the contribution of the individual 
detectors to the fused model and whether the effectiveness of fusion remains 
consistent across SWaT and WADI as is shown in Figure~\ref{fig:experimental-design-workflow}.

\subsection{Official SWaT and WADI Datasets}

The conducted experiments 
used the official SWaT and WADI datasets. SWaT represents a six-stage water-treatment facility containing sensors, pumps, valves, chemical-dosing units, PLCs, and a SCADA system \cite{goh2017swat,goh2017anomaly}. WADI represents a larger water-distribution testbed with multiple distribution zones and a broader set of process variables \cite{ahmed2017wadi}.

\begin{figure}[!htbp]
    \centering
    \includegraphics[
        width=0.82\textwidth,
        keepaspectratio
    ]{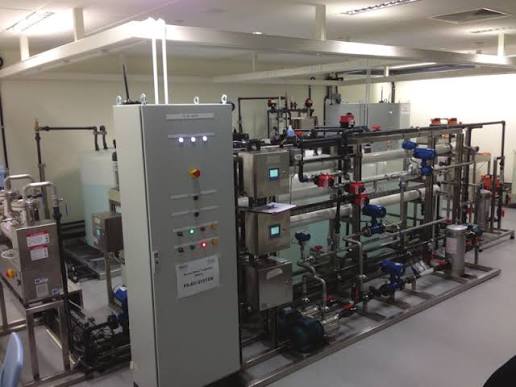}
    \caption{Physical Secure Water Treatment (SWaT) testbed courtesy of 
    iTrust, SUTD.}
    \label{fig:swat-testbed}
\end{figure}

The SWaT testbed is a scaled-down,
industry-compliant water-treatment facility comprising six
interconnected treatment stages. Its physical and cyber components
include tanks, pumps, valves, sensors, actuators, PLCs, SCADA
infrastructure, and a process historian \cite{goh2017anomaly}.
Figure~\ref{fig:swat-testbed} shows the physical facility from which
the SWaT process measurements were collected.

SWaT contained 495,000 normal-reference observations and 449,919 attack-period observations. Its embedded labels identified 54,621 attack observations. The recorded data contained 51 process variables, of which 50 were retained for modeling after applying the feature policy described in subsequent section of this paper.

On the other hand, WADI contained 1,209,601 normal-reference observations and 172,801 attack-period observations. The reconstructed official attack labels identified 9,985 attack observations. Of the 127 recorded process variables, four entirely missing variables are removed, resulting in 123 model variables. Table~\ref{tab:dataset-summary} summarizes the processed datasets. The normal-reference periods were used to learn legitimate process behavior and fit preprocessing parameters. The attack-period data were partitioned chronologically into supervised training, validation, and untouched testing sets.

\subsection{Ground-Truth and Label Reconciliation}

The official scenario documentation and the labels embedded in the process files were reconciled before constructing the experimental partitions as is shown in Table~\ref{tab:dataset-summary}. This step was necessary because the embedded binary labels identify attack observations but do not provide complete component- and zone-level ground truth.

For SWaT, the official attack workbook contained 36 physical attack intervals. The embedded labels contain an additional 12-minute attack interval that is absent from the workbook. This interval was retained as a detection event but excluded from component-localization evaluation because no official target component was available. The documented tag \texttt{DIT301} was reconciled with the recorded variable \texttt{DPIT301}. The target \texttt{MV504} remains in the scenario metadata but could not be evaluated at the feature level because it was absent from the recorded process variables. The final SWaT package therefore contained 37 detection events, of which 36 originated from the official physical-attack descriptions.

\begin{table}[!htbp]
\centering
\caption{Summary of the official datasets after label reconciliation.}
\label{tab:dataset-summary}
\small
\begin{tabular}{lrr}
\toprule
\textbf{Characteristic} & \textbf{SWaT} & \textbf{WADI} \\
\midrule
Normal-reference observations  & 495,000 & 1,209,601 \\
Attack-period observations     & 449,919 & 172,801 \\
Attack-labeled observations   & 54,621  & 9,985 \\
Official physical scenarios    & 36      & 15 \\
Detection events represented   & 37      & 15 \\
Recorded process variables     & 51      & 127 \\
Final model variables          & 50      & 123 \\
\bottomrule
\end{tabular}
\end{table}

For WADI, the official scenario descriptions were aligned with the attack-period timestamps to reconstruct 15 attack events. The resulting labels contained 9,985 attack observations and 162,816 normal observations. Where attack scenarios overlap, all applicable event and component labels were retained. Each documented attack target was subsequently mapped to its corresponding physical component and distribution zone. Binary detection labels, event identifiers, target-component labels, and zone labels were stored separately. This separation prevents the absence of component metadata from altering the binary attack-detection ground truth.

\subsection{Preprocessing and Feature Policy}

Preprocessing was performed independently for SWaT and WADI. Variables that were entirely missing were removed, while isolated missing measurements were interpolated chronologically. In WADI, four process variables were entirely missing and were therefore excluded. Fifty isolated mising values in the WADI normal-reference period were interpolated using neighboring observations.

An audit of the official WADI release identified a persistent scale discontinuity in \texttt{2B\_AIT\_002\_PV}. A total of 94,226 affected attack-period values were divided by 1,000 to restore consistency with the normal-reference range. Every modified observation was preserved in a scale-correction audit file.

For each dataset, standardization parameters were fitted exclusively on the normal-reference period as shown in equation 19:

\begin{equation}
x_{t,j}^{\prime}
=
\frac{x_{t,j}-\mu_{j}^{N}}
{\sigma_{j}^{N}},
\label{eq:normal-scaling}
\end{equation}

where $\mu_{j}^{N}$ and $\sigma_{j}^{N}$ were calculated from normal-reference observations only. Standardized values were capped to $[-10,10]$ to limit the influence of extreme numerical values without removing the corresponding observations.

Variables that remained constant during normal operation were retained when they were documented attack targets or if they changed during an attack. This policy preserved actuator and controller states whose normal constancy may itself provide useful attack evidence. In SWaT, \texttt{AIT201} exhibited a persistent validation-period operating-regime shift: approximately 99.9966\% of validation-normal observations exceeded the standardized cap. Because it was not an official direct attack target, it was excluded using validation-normal evidence before final test evaluation. No test labels were used in making this decision. The final feature sets contained 50 SWaT variables and 123 WADI variables. Causal temporal features were constructed separately within each partition. Rolling staticstics  were reinitialized at partition boundaries so that training, validation, and testing observations cannot influence one another.

\subsection{Event-Safe Chronological Partitions}

The attack-period observations were divided chronologically while preserving complete attack events. Partition boundaries were placed at the midpoint between the end of the final event in one partition and the beginning of the first event in the next. Consequently, all normal observations occurring between adjacent events were retained without splitting either attack.

In SWaT, the training partition contained 22 events, the validation partition contained eight events, and the untouched test partition contained seven events. In WADI, the corresponding partitions contained eight, three, and four events. Table~\ref{tab:event-safe-partitions} presents the resulting partitions.

\begin{table}[!htbp]
\centering
\caption{Chronological event-safe partitions used in the experiments.}
\label{tab:event-safe-partitions}
\small
\begin{tabular}{llrrrr}
\toprule
\textbf{Dataset} &
\textbf{Partition} &
\textbf{Observations} &
\textbf{Normal} &
\textbf{Attack} &
\textbf{Events} \\
\midrule
SWaT & Training   & 213,784 & 202,027 & 11,757 & 22 \\
     & Validation & 157,933 & 119,228 & 38,705 & 8  \\
     & Testing    & 78,202  & 74,043  & 4,159  & 7  \\
\midrule
WADI & Training   & 116,540 & 109,852 & 6,688  & 8  \\
     & Validation & 34,240  & 32,715  & 1,525  & 3  \\
     & Testing    & 22,021  & 20,249  & 1,772  & 4  \\
\bottomrule
\end{tabular}
\end{table}

This protocol differs from a random observation-level split. Observations from the same attack cannot appear in multiple partitions, and all test events occur chronologically after the events used for model training and validation. The resulting evaluation therefore measures generalization to later attack scenarios rather than recognition of observations drawn from previously observed events.

\subsection{Implementation and Model Configuration}

All experiments used a fixed random seed of 42. For each dataset,
200,000 observations were sampled from the normal-reference period to
form the normal-modelling pool. Preprocessing parameters, anomaly-score
reference distributions, and model-selection decisions were derived
without using test labels.

The SWaT autoencoder used the architecture
\(50\!-\!32\!-\!16\!-\!8\!-\!16\!-\!32\!-\!50\), whereas WADI used
\(123\!-\!64\!-\!24\!-\!64\!-\!123\). Both models were trained using
Adam with a learning rate of \(10^{-3}\), weight decay of \(10^{-5}\),
and a maximum of 30 epochs. Batch sizes of 512 and 1,024 were used for
SWaT and WADI, respectively. Early stopping used a patience of five
epochs based on reconstruction loss from held-out normal-reference
observations.

\begin{figure*}[!htbp]
\centering
\includegraphics[width=0.95\textwidth]{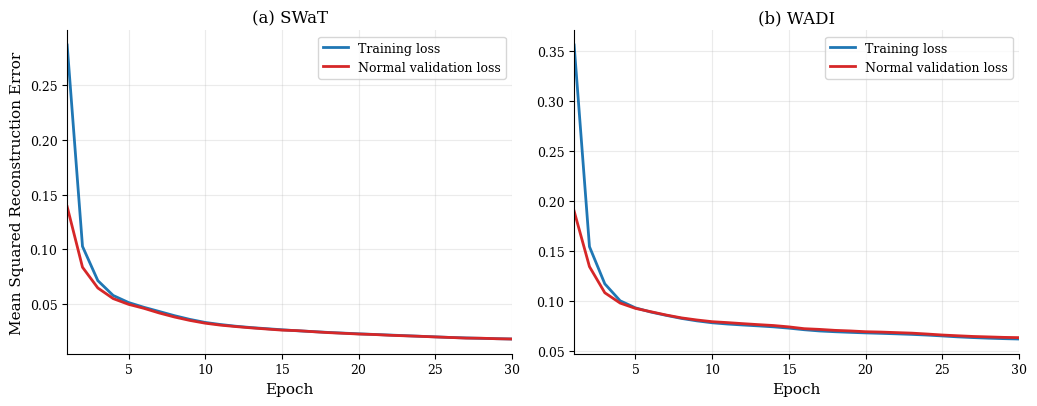}
\caption{Autoencoder training and validation losses on normal-reference
observations for (a) SWaT and (b) WADI. Both models exhibit stable
convergence over 30 training epochs.}
\label{fig:autoencoder-learning-curves}
\end{figure*}

Figure~\ref{fig:autoencoder-learning-curves} shows the optimization
traces for both datasets. The training and normal-validation losses
decrease consistently and remain closely aligned, indicating stable
normal-behavior learning without a widening validation gap.

The SWaT Isolation Forest used 300 estimators and a maximum sample of
100,000 observations, whereas WADI used 200 estimators fitted to a
100,000-observation normal subset, with 4,096 observations sampled per
tree. The SWaT temporal XGBoost model used 300 trees, depth five, and a
learning rate of 0.05; WADI used 600 trees, depth six, and a learning
rate of 0.04. Row subsampling was 0.80 for SWaT and 0.85 for WADI, while
feature subsampling was 0.80 for both. Histogram-based tree construction
was used, and class weighting reflected the ratio of normal to attack
observations in each supervised training partition.

Temporal features were calculated using a causal ten-observation
window. Fusion weights were explored in increments of 0.05 and selected
by maximizing validation PR--AUC. Detector-specific decision thresholds
were selected on validation data under the constraint
\(\mathrm{FPR}\leq0.01\). Once selected, preprocessing parameters,
model parameters, calibration distributions, fusion weights, and
decision thresholds were frozen before test evaluation.

\subsection{Baselines and Ablation Configurations}

The proposed CPS-ADL framework was compared with each constituent detector
operating independently. The autoencoder baseline used calibrated
reconstruction error, Isolation Forest used the calibrated isolation
score, and temporal XGBoost used supervised causal temporal features.
These single-detector configurations established whether fusion
improved upon the individual modelling approaches.

Let \(\mathcal{M}=\{\mathrm{AE},\mathrm{IF},\mathrm{XGB}\}\) denote
the three detectors. The ablation study evaluated every non-empty
subset \(\mathcal{C}\subseteq\mathcal{M}\), resulting in
\(2^{3}-1=7\) configurations: the three individual detectors, the
three pairwise combinations, and the complete three-detector
framework. For each configuration \(\mathcal{C}\), the fused score was
calculated as

\begin{equation}
s_{\mathcal{C}}(t)
=
\sum_{m\in\mathcal{C}}
w_m\widetilde{s}_m(t),
\qquad
w_m\geq0,
\qquad
\sum_{m\in\mathcal{C}}w_m=1,
\label{eq:ablation-fusion}
\end{equation}

where \(\widetilde{s}_m(t)\) represented the calibrated score from
detector \(m\), and \(w_m\) represented its fusion weight. A
single-detector baseline corresponded to the special case in which its
weight equalled one.

For every multi-detector configuration, the weights were selected
independently by maximizing validation PR--AUC. A separate decision
threshold was then selected under the validation constraint
\(\mathrm{FPR}\leq0.01\). Test labels were not used to select models,
weights, or thresholds. The ablation study therefore determined
whether each detector contributed complementary evidence beyond its
individual performance.

\subsection{Evaluation Metrics}

Observation-level detection was evaluated using precision, recall,
\(F_1\)-score, false-positive rate, balanced accuracy, ROC--AUC, and
PR--AUC. Precision, recall, and \(F_1\) were calculated as

\begin{equation}
\mathrm{Precision}
=
\frac{TP}{TP+FP},
\qquad
\mathrm{Recall}
=
\frac{TP}{TP+FN},
\end{equation}

\begin{equation}
F_1
=
2
\frac{
\mathrm{Precision}\times\mathrm{Recall}
}{
\mathrm{Precision}+\mathrm{Recall}
}.
\end{equation}

The false-positive rate and balanced accuracy were calculated as

\begin{equation}
\mathrm{FPR}
=
\frac{FP}{FP+TN},
\end{equation}

\begin{equation}
\mathrm{Balanced\ Accuracy}
=
\frac{1}{2}
\left(
\frac{TP}{TP+FN}
+
\frac{TN}{TN+FP}
\right).
\end{equation}

ROC--AUC measured the ability of each detector to rank attack
observations above normal observations across decision thresholds.
PR--AUC was emphasized because attack observations constituted a
minority class and precision--recall evaluation is more informative
under class imbalance \cite{saito2015precision}.

Event-level evaluation reported the number and proportion of official
test events detected. An event was considered detected when at least
one observation within its official interval exceeded the selected
threshold. Mean and median detection delays were calculated only across
detected events.

Component localization was evaluated using top-1, top-3, and top-5 hit
rates. An event was counted as a hit when at least one documented target
component appeared within the corresponding ranked set. True-component
recall at rank five measured the proportion of all documented target
components recovered among the five highest-ranked components. Zone
accuracy measured whether the predicted process zone matched at least
one documented affected zone. Localization metrics were reported both across all test events and,
where explicitly stated, across ensemble-detected events. This
distinction prevented undetected events from being interpreted as
successful localization outcomes.

\subsection{Reproducibility and Leakage Controls}

Several controls were applied to support reproducibility and prevent information leakage. Dataset hashes, preprocessing audits, label mappings, event metadata, feature lists, and partition boundaries were retained. Scalers and anomaly-score calibration distributions were fitted without test observations, temporal features were constructed causally within each partition, and complete attack events were assigned to only one partition.

Model configurations, feature-policy decisions, fusion weights, and detection thresholds were selected using only the training and validation partitions. Test labels were accessed only during the final evaluation and were not used to revise the models, weights, or thresholds.

The preserved experimental package included scaler parameters, trained model states, anomaly scores, frozen thresholds, test predictions, event-level results, localization rankings, SHAP contributions, ablation outputs, and publication figures. These artifacts provided an auditable connection between the official datasets, the experimental implementation, and the reported results.

\section{Results}
\label{sec:results}

\subsection{Validation-Based Model Selection}

Table~\ref{tab:validation-model-selection} reports the ranking
performance obtained during validation. On WADI, the late-fusion
ensemble achieved a ROC--AUC of 0.9771 and a PR--AUC of 0.7321,
outperforming the three individual detectors. Validation selected
weights of 0.60, 0.10, and 0.30 for the autoencoder, Isolation Forest,
and temporal XGBoost, respectively.

\begin{figure*}[!t]
\centering
\includegraphics[width=\textwidth]
{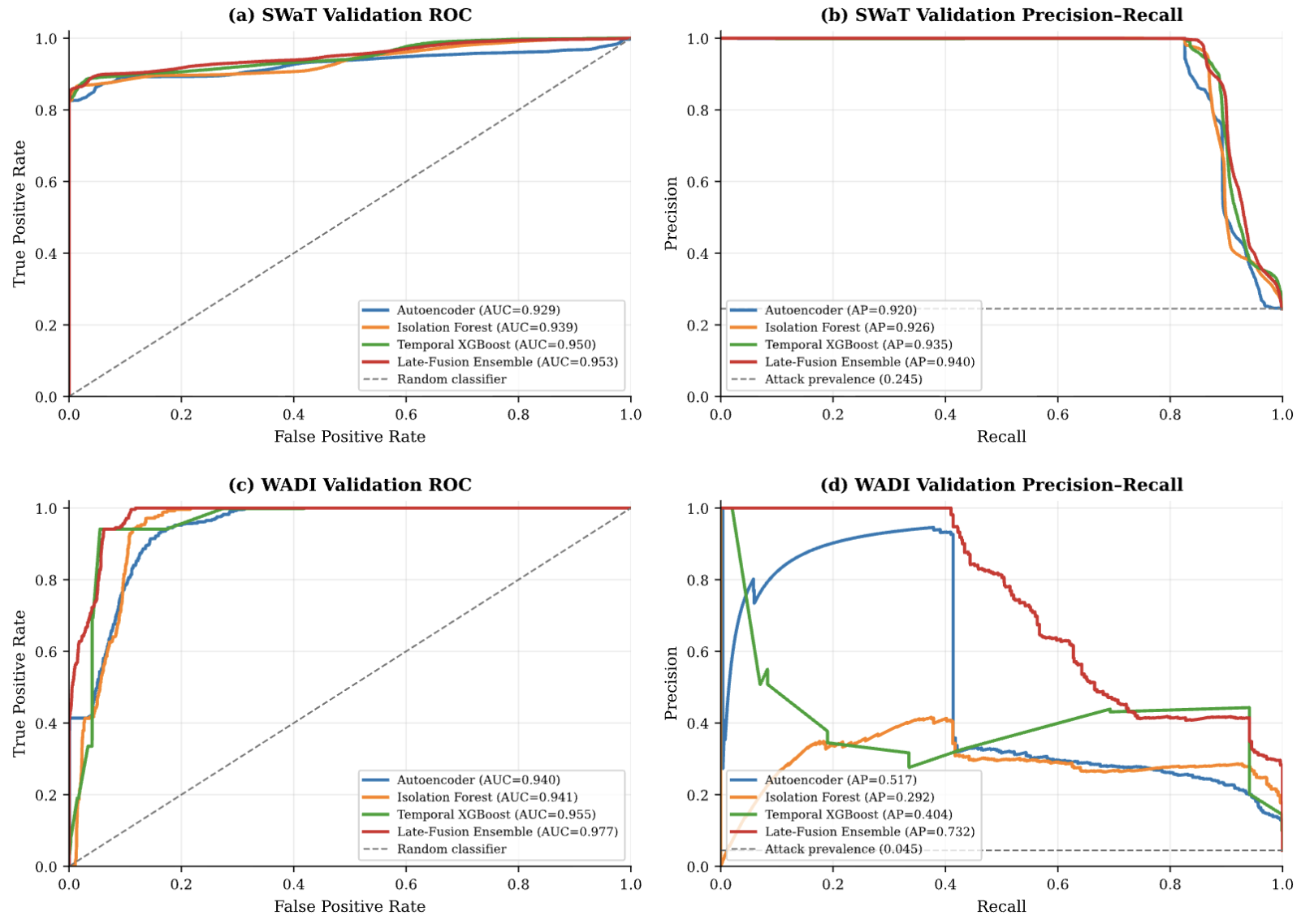}
\caption{Validation ranking performance for SWaT and WADI:
(a) SWaT ROC, (b) SWaT precision--recall, (c) WADI ROC, and
(d) WADI precision--recall curves. Dashed diagonal lines represent
random classification, whereas dashed horizontal lines represent the
dataset-specific attack prevalence.}
\label{fig:validation-curves}
\end{figure*}

On SWaT, temporal XGBoost produced the strongest individual validation
performance, with a ROC--AUC of 0.9495 and a PR--AUC of 0.9349. Late
fusion increased these values to 0.9528 and 0.9395, respectively.
Figure~\ref{fig:validation-curves} presents the corresponding ROC and
precision--recall curves for both datasets. The WADI
precision--recall curves exhibited more pronounced stepwise changes
because attack observations constituted only 4.45\% of the validation
partition and occurred in temporally contiguous events. Repeated or
closely grouped detector scores consequently caused multiple
observations to cross particular decision thresholds simultaneously.
Despite this class imbalance, the late-fusion ensemble maintained
higher precision across a broader recall range and achieved the
strongest WADI validation PR--AUC.

\begin{figure}[!htbp]
\centering
\includegraphics[width=0.72\textwidth]{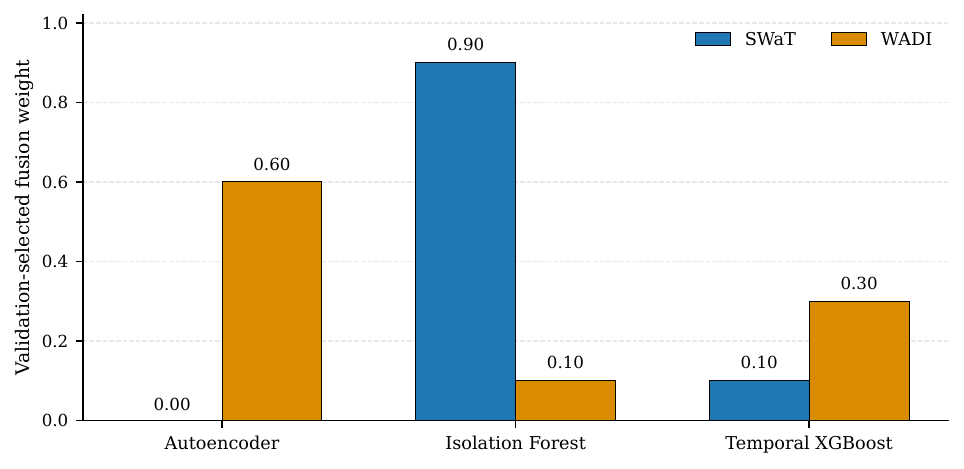}
\caption{Validation-selected late-fusion weights for SWaT and WADI.}
\label{fig:swat-fusion-weights}
\end{figure}

The validation-selected weights for both datasets are compared in
Figure~\ref{fig:swat-fusion-weights}. SWaT assigned a weight of 0.90 to
Isolation Forest, 0.10 to temporal XGBoost, and zero to the
autoencoder. The zero weight indicated that the autoencoder provided
no additional validation benefit after accounting for the other
detector scores. In contrast, WADI assigned weights of 0.60, 0.10,
and 0.30 to the autoencoder, Isolation Forest, and temporal XGBoost,
respectively. These contrasting weight distributions demonstrated
that detector complementarity was dataset-specific. Both
configurations were frozen before evaluation on the untouched test
partitions.

\begin{table}[!htbp]
\centering
\caption{Validation performance and selected late-fusion configurations.}
\label{tab:validation-model-selection}
\small
\begin{tabular}{llrr}
\toprule
\textbf{Dataset} & \textbf{Method} & \textbf{ROC--AUC} & \textbf{PR--AUC} \\
\midrule
SWaT & Autoencoder          & 0.9289 & 0.9203 \\
     & Isolation Forest     & 0.9387 & 0.9261 \\
     & Temporal XGBoost     & 0.9495 & 0.9349 \\
     & Late-fusion ensemble & \textbf{0.9528} & \textbf{0.9395} \\
\midrule
WADI & Autoencoder          & 0.9401 & 0.5166 \\
     & Isolation Forest     & 0.9408 & 0.2917 \\
     & Temporal XGBoost     & 0.9549 & 0.4038 \\
     & Late-fusion ensemble & \textbf{0.9771} & \textbf{0.7321} \\
\bottomrule
\end{tabular}
\end{table}

The validation results supported dataset-specific fusion rather than
a universal weighting policy. However, improved validation performance
did not necessarily imply equivalent performance on chronologically
later attacks. This distinction was therefore examined using the
untouched test partitions.

\subsection{Untouched-Test Detection Performance}

Table~\ref{tab:test-results} presents the final observation-level results. On WADI, the proposed late-fusion ensemble achieved the highest $F_1$-score of 0.3184, ROC--AUC of 0.8390, and balanced accuracy of 0.6040. Its recall of 0.2240 exceeded the autoencoder recall of 0.1529, although the autoencoder retained higher precision and PR--AUC. Late fusion therefore increased attack coverage at the cost of additional false-positive alerts.

\begin{figure}[!htbp]
\centering
\includegraphics[
    width=0.95\textwidth,
    keepaspectratio
]{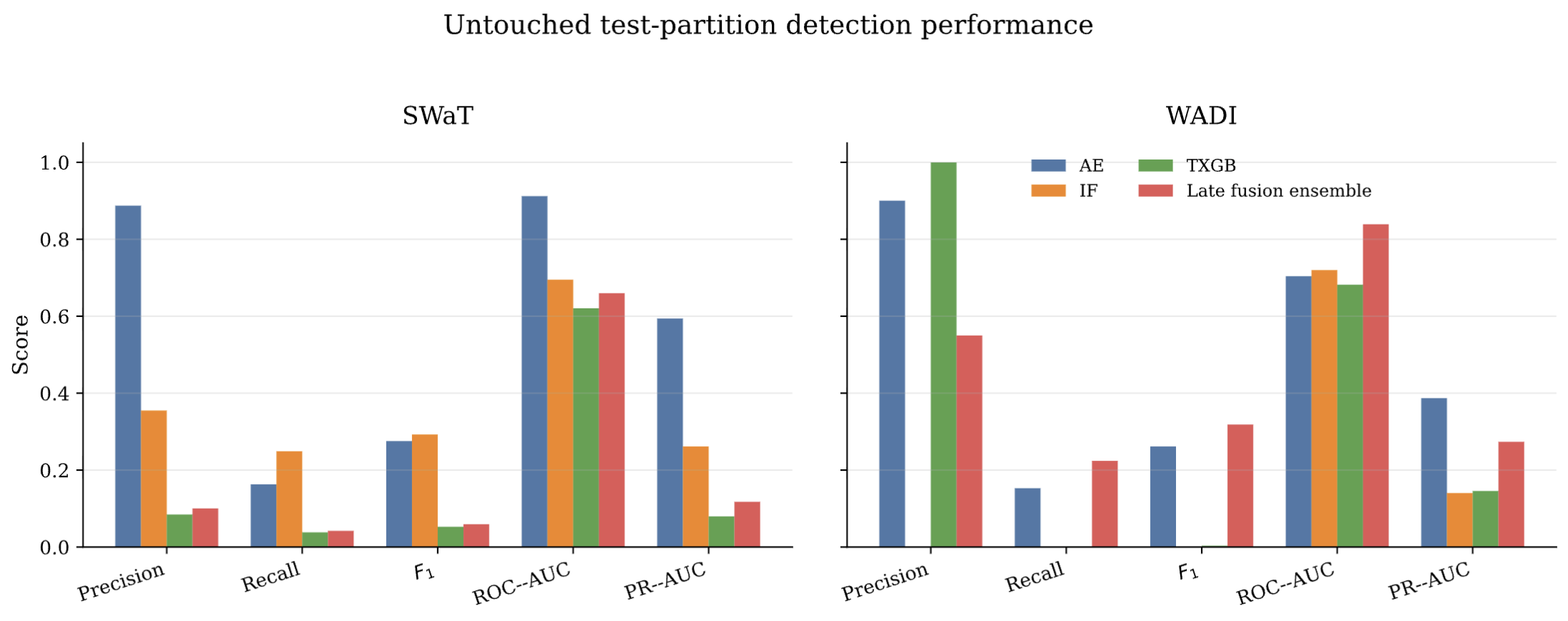}
\caption{Observation-level performance on the untouched SWaT and WADI test partitions.}
\label{fig:combined-detection}
\end{figure}

SWaT produced a different ordering. The autoencoder obtained the highest precision, ROC--AUC, and PR--AUC, reaching 0.8874, 0.9121, and 0.5940, respectively. Isolation Forest achieved the highest SWaT recall and $F_1$-score, with values of 0.2489 and 0.2925. The proposed late fusion ensemble achieved an $F_1$-score of only 0.0593 and did not outperform the strongest individual detectors. This negative result shows that validation-calibrated fusion does not transfer uniformly across operating regimes. Figure~\ref{fig:combined-detection} compares the principal observation-level metrics across both datasets.

\begin{table*}[t]
\centering
\caption{Detection performance on untouched test partitions.}
\label{tab:test-results}
\resizebox{\textwidth}{!}{%
\begin{tabular}{llrrrrrrr}
\toprule
Dataset & Method & Precision & Recall & $F_1$ & ROC--AUC & PR--AUC & FPR & Balanced acc.\\
\midrule
SWaT & Autoencoder & 0.8874 & 0.1630 & 0.2754 & 0.9121 & 0.5940 & 0.0012 & 0.5809\\
 & Isolation Forest & 0.3548 & 0.2489 & \textbf{0.2925} & 0.6949 & 0.2614 & 0.0254 & 0.6117\\
 & Temporal XGBoost & 0.0846 & 0.0382 & 0.0527 & 0.6206 & 0.0797 & 0.0232 & 0.5075\\
 & Late-fusion ensemble & 0.1004 & 0.0421 & 0.0593 & 0.6598 & 0.1176 & 0.0212 & 0.5105\\
\midrule
WADI & Autoencoder & 0.9003 & 0.1529 & 0.2615 & 0.7040 & \textbf{0.3870} & 0.0015 & 0.5757\\
 & Isolation Forest & 0.0000 & 0.0000 & 0.0000 & 0.7198 & 0.1403 & 0.0003 & 0.4999\\
 & Temporal XGBoost & 1.0000 & 0.0017 & 0.0034 & 0.6819 & 0.1457 & 0.0000 & 0.5008\\
 & Late-fusion ensemble & 0.5499 & 0.2240 & \textbf{0.3184} & \textbf{0.8390} & 0.2735 & 0.0161 & \textbf{0.6040}\\
\bottomrule
\end{tabular}
}
\end{table*}

\begin{figure*}[t]
\centering
\includegraphics[
    width=\textwidth,
    keepaspectratio
]{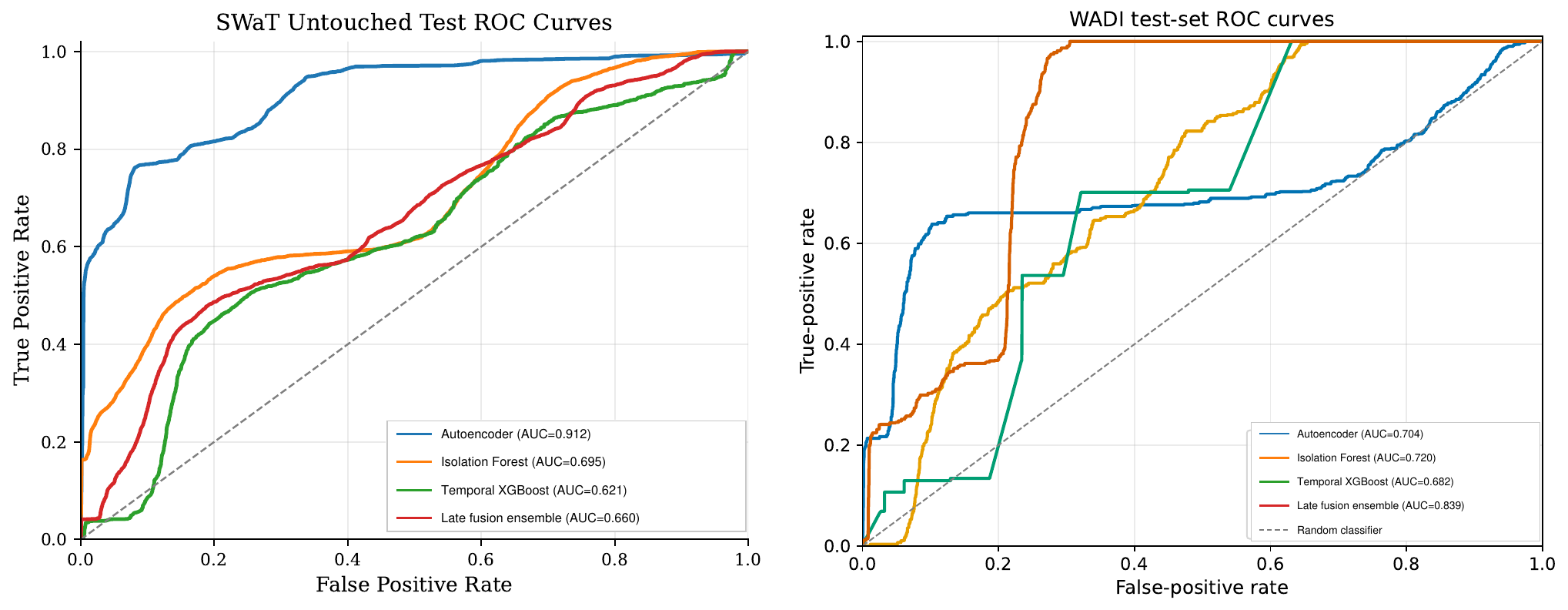}
\caption{Untouched-test ROC curves for SWaT (left) and WADI
(right), demonstrating dataset-dependent generalization.}
\label{fig:test-roc-curves}
\end{figure*}

\begin{figure*}[t]
\centering
\includegraphics[
    width=\textwidth,
    keepaspectratio
]{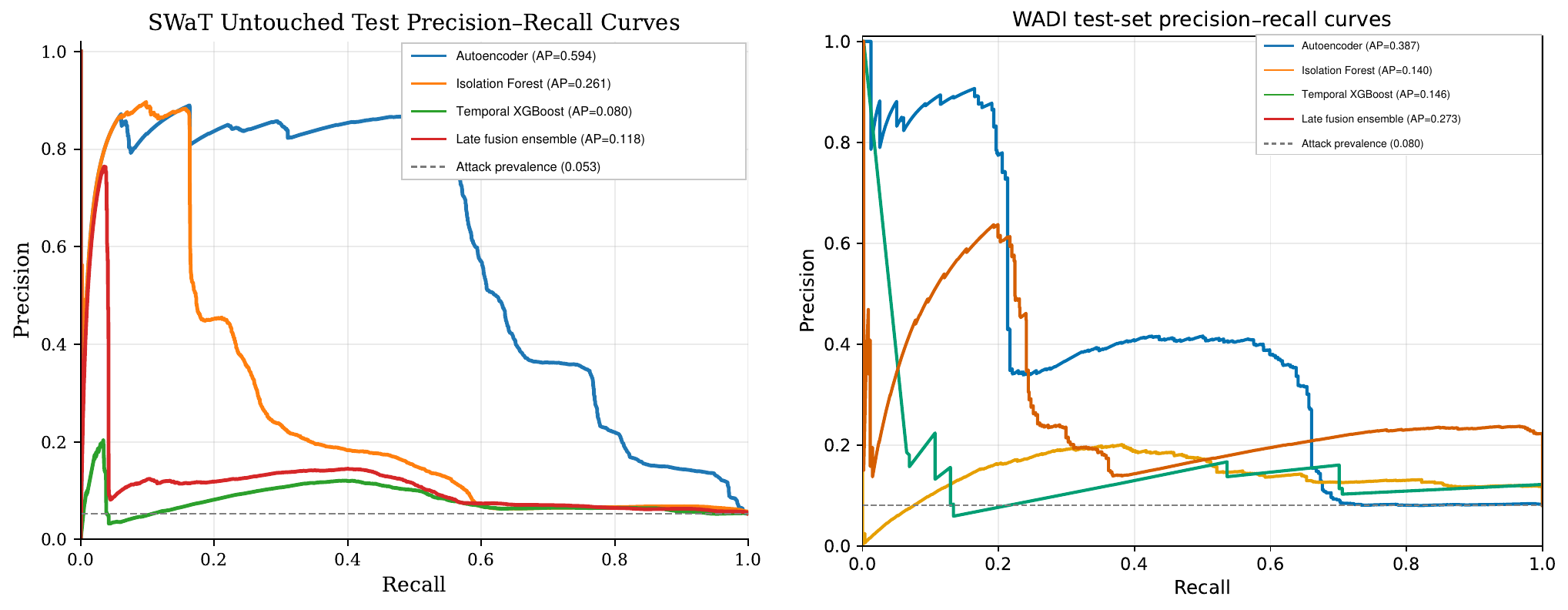}
\caption{Untouched-test precision--recall curves for SWaT (left)
and WADI (right). Dashed prevalence baselines emphasize the class
imbalance in both test partitions.}
\label{fig:test-pr-curves}
\end{figure*}

Figures~\ref{fig:test-roc-curves} and~\ref{fig:test-pr-curves} present threshold-independent ranking performance. The SWaT autoencoder remained stronger than the temporal and fused detectors on the later test period. On WADI, the ensemble achieved the strongest ROC--AUC, while the autoencoder retained the largest PR--AUC. This difference is important under class imbalance because precision--recall curves directly expose the purity and coverage of attack alerts.

Event-level results are presented in Table~\ref{tab:event-level-results}. The WADI ensemble detected three of four test events, producing an event-detection rate of 0.7500 and a median delay of 25~s. The autoencoder detected two WADI events, temporal XGBoost detected one, and Isolation Forest detected none at its validation-selected threshold.

For SWaT, Isolation Forest detected five of seven events and achieved the highest event-detection rate of 0.7143. The proposed late-fusion ensemble detected three events with a median delay of 187~s, while the autoencoder and temporal XGBoost each detected two events. These results demonstrate that high observation-level precision does not necessarily translate into broad event coverage. 

\begin{figure*}[!htbp]
    \centering
    \includegraphics[
        width=\textwidth,
        keepaspectratio
    ]{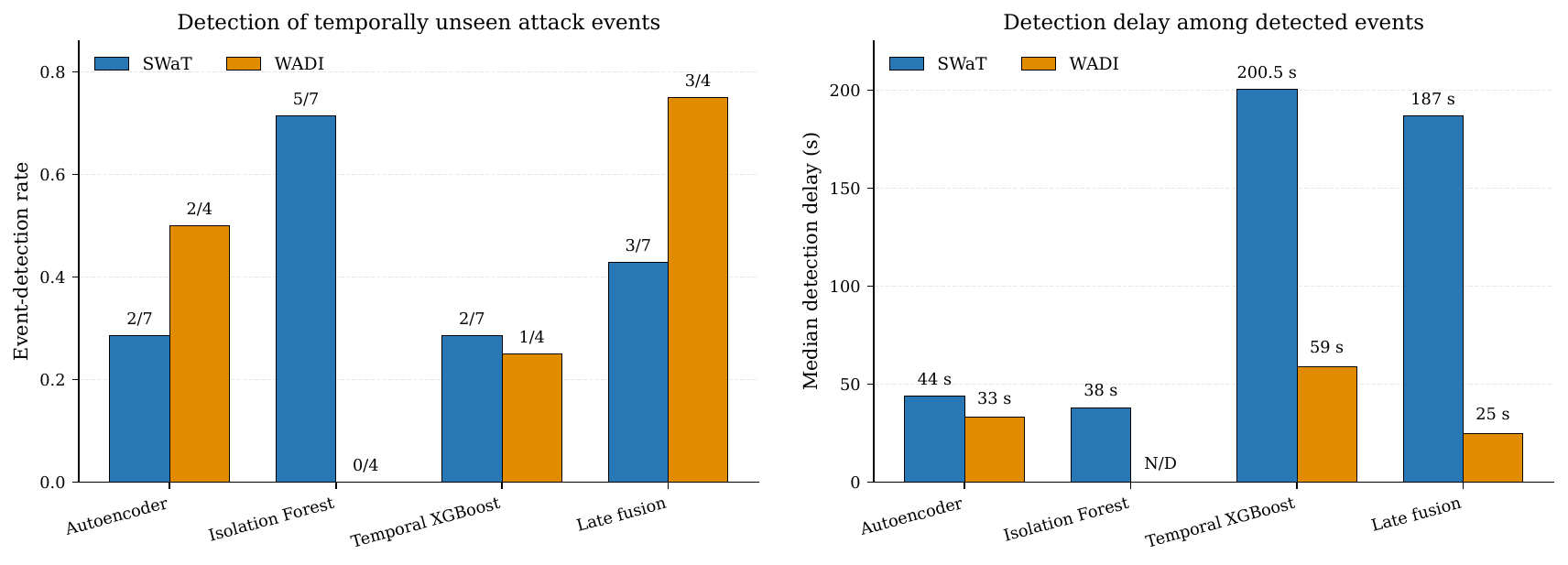}
    \caption{Event-detection rates and median delays for temporally unseen
SWaT and WADI attacks. }
    \label{fig:event-performance}
\end{figure*}

Figure~\ref{fig:event-performance} summarizes the event-detection rates and median delays across the two datasets. The fractions above the bars indicate detected events over total test
events. For SWaT, the autoencoder, Isolation Forest, temporal XGBoost,
and late fusion detected $2/7$, $5/7$, $2/7$, and $3/7$ events,
respectively; for WADI, they detected $2/4$, $0/4$, $1/4$, and $3/4$.
N/D indicates that the WADI Isolation Forest delay was undefined because
it detected no event; all other delay labels report median seconds.

\begin{landscape}
\begin{figure}[p]
\centering
\includegraphics[
    width=0.99\linewidth,
    keepaspectratio
]{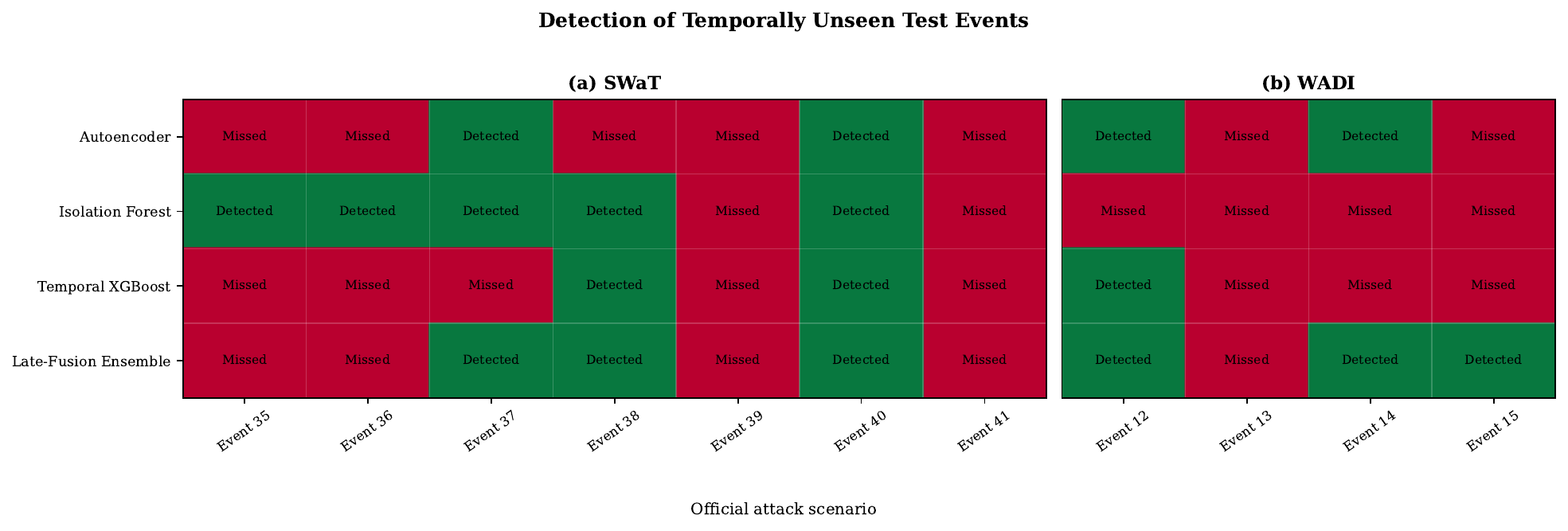}
\caption{Per-event detection outcomes on the untouched SWaT and WADI
test partitions. Green cells denote detected events, whereas red cells
denote missed events.}
\label{fig:event-detection-matrix}
\end{figure}
\end{landscape}

Figure~\ref{fig:event-detection-matrix} resolves event coverage at the
individual-event level for both datasets. On SWaT, the autoencoder
detected Events 37 and 40, whereas Isolation Forest detected Events 35,
36, 37, 38, and 40. Temporal XGBoost detected Events 38 and 40, while
the late-fusion ensemble detected Events 37, 38, and 40. Isolation
Forest therefore provided the broadest SWaT event coverage, detecting
five of seven events and outperforming the fused configuration.

On WADI, the autoencoder detected Events 12 and 14, temporal XGBoost
detected only Event 12, and Isolation Forest detected none. The
late-fusion ensemble detected Events 12, 14, and 15, thereby providing
the broadest WADI event coverage. All detectors missed Event 13,
indicating that this attack remained difficult under the frozen
validation-selected thresholds. These contrasting outcomes show that
late fusion exploited complementary detector responses on WADI but did
not provide the same benefit on SWaT.

\begin{table*}[t]
\centering
\caption{Event-level performance on temporally unseen attacks.}
\label{tab:event-level-results}
\scriptsize
\resizebox{\textwidth}{!}{%
\begin{tabular}{llrrrrr}
\toprule
\textbf{Dataset} &
\textbf{Method} &
\textbf{Detected} &
\textbf{Total} &
\textbf{Detection rate} &
\textbf{Mean delay (s)} &
\textbf{Median delay (s)} \\
\midrule
SWaT
& Autoencoder         & 2 & 7 & 0.2857 & 44.0  & 44.0 \\
& Isolation Forest     & 5 & 7 & \textbf{0.7143} & 24.4  & \textbf{38.0} \\
& Temporal XGBoost     & 2 & 7 & 0.2857 & 200.5 & 200.5 \\
& Late-fusion ensemble & 3 & 7 & 0.4286 & 191.0 & 187.0 \\
\midrule
WADI
& Autoencoder         & 2 & 4 & 0.5000 & 33.0  & 33.0 \\
& Isolation Forest     & 0 & 4 & 0.0000 & --    & -- \\
& Temporal XGBoost     & 1 & 4 & 0.2500 & 59.0  & 59.0 \\
& Late-fusion ensemble & 3 & 4 & \textbf{0.7500} & 100.0 & \textbf{25.0} \\
\bottomrule
\end{tabular}%
}
\end{table*}

\begin{figure*}[!t]
    \centering
    \includegraphics[
        width=\textwidth,
        keepaspectratio
    ]{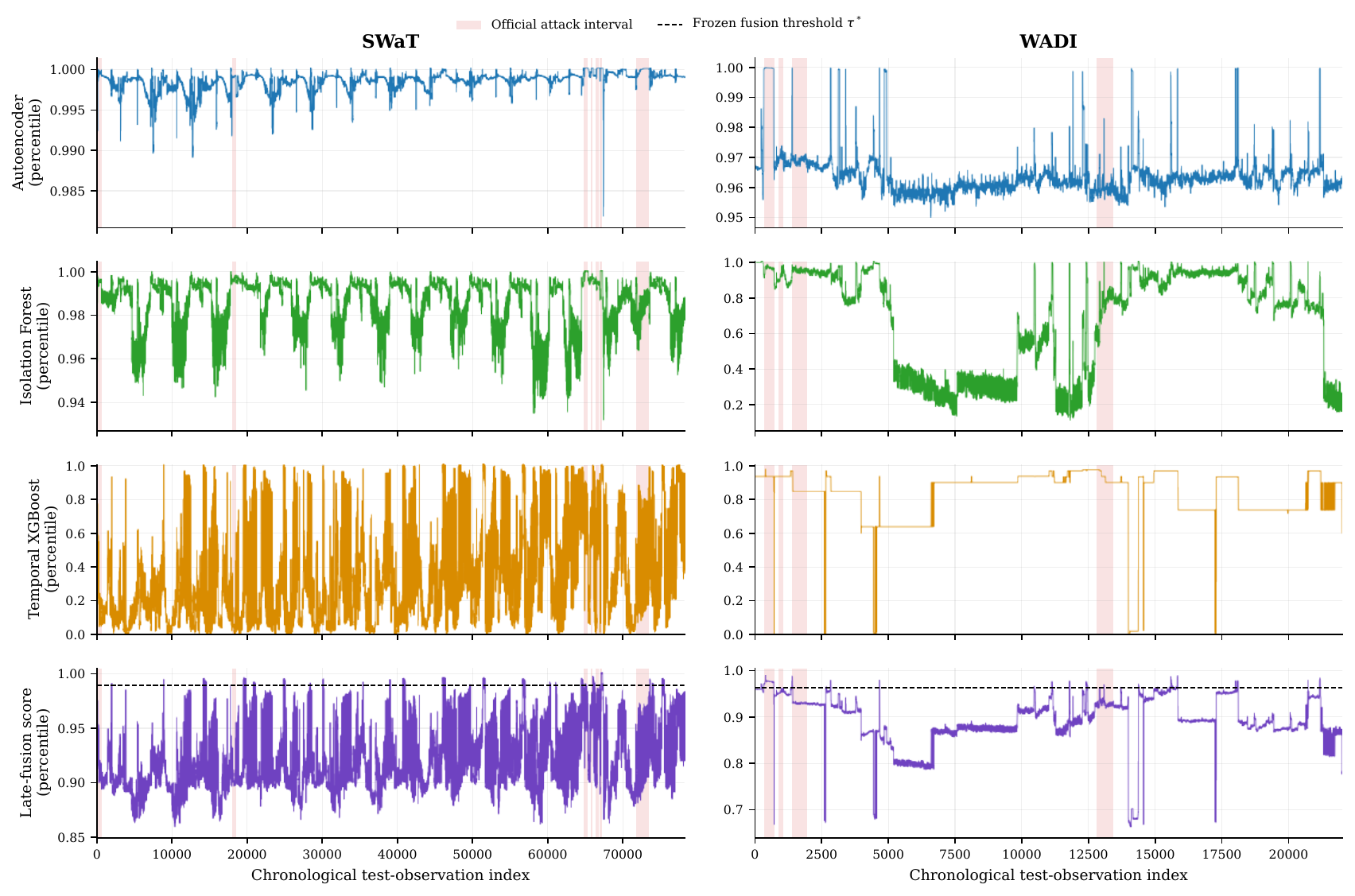}
    \caption{Calibrated detector and late-fusion scores across the
    untouched SWaT (left) and WADI (right) test partitions. Shaded
    regions denote official attack intervals; dashed horizontal lines
    in the fused-score panels denote the validation-selected fusion
    thresholds $\tau^{*}$ frozen before test evaluation.}
    \label{fig:calibrated-score-streams}
\end{figure*}

Figure~\ref{fig:calibrated-score-streams} shows how the calibrated
detector scores evolved across the untouched chronological test
partitions. The shaded intervals denote official attacks, while the
dashed lines in the fused-score panels represent the validation-selected
fusion thresholds frozen before test evaluation. The score trajectories
illustrate the dataset-dependent behavior of the individual detectors
and help explain why late fusion improved event coverage on WADI but did
not outperform the strongest individual detector on SWaT.

Figure~\ref{fig:calibrated-score-streams} helps explain the observed
test performance. On WADI, the detectors produced complementary
responses across the attack intervals, allowing late fusion to detect
three of four unseen events. However, many attack observations remained
below the frozen fusion threshold, resulting in a recall of 0.2240 and
an $F_1$-score of 0.3184. On SWaT, several attack intervals produced
weak or transient fused responses, while elevated scores also occurred
outside the documented attacks. Consequently, the ensemble detected
only three of seven events and achieved an $F_1$-score of 0.0593.
Isolation Forest performed better independently on SWaT, detecting five
events, indicating that its useful anomaly evidence was not consistently
preserved by the validation-selected fusion rule. These results show
that complementary detector behavior benefited WADI, whereas the
validation gains observed for SWaT did not transfer reliably to the
chronologically later attack events.

\subsection{Fusion Ablation Study}

The ablation study evaluates all non-empty combinations of the three detector scores under a common percentile-calibration and validation-selection procedure. Table~\ref{tab:fusion-ablation} reports the selected weights, test $F_1$, PR--AUC, and event coverage. The single-detector rows in this table were recalibrated ablation configurations and were therefore distinguished from the independently thresholded baselines in Table~\ref{tab:test-results}.

On WADI, combining the autoencoder and temporal XGBoost produced the highest ablation $F_1$-score of 0.3357 and detected three of four events with a median delay of 2~s. Adding Isolation Forest produced a slightly lower $F_1$-score of 0.3184 but increased ROC--AUC to 0.8390 and PR--AUC to 0.2735. The full combination therefore improved ranking performance, while the two-model combination provided the strongest thresholded $F_1$ and shortest median delay.

\begin{figure}[!htbp]
\centering
\includegraphics[width=0.92\textwidth]{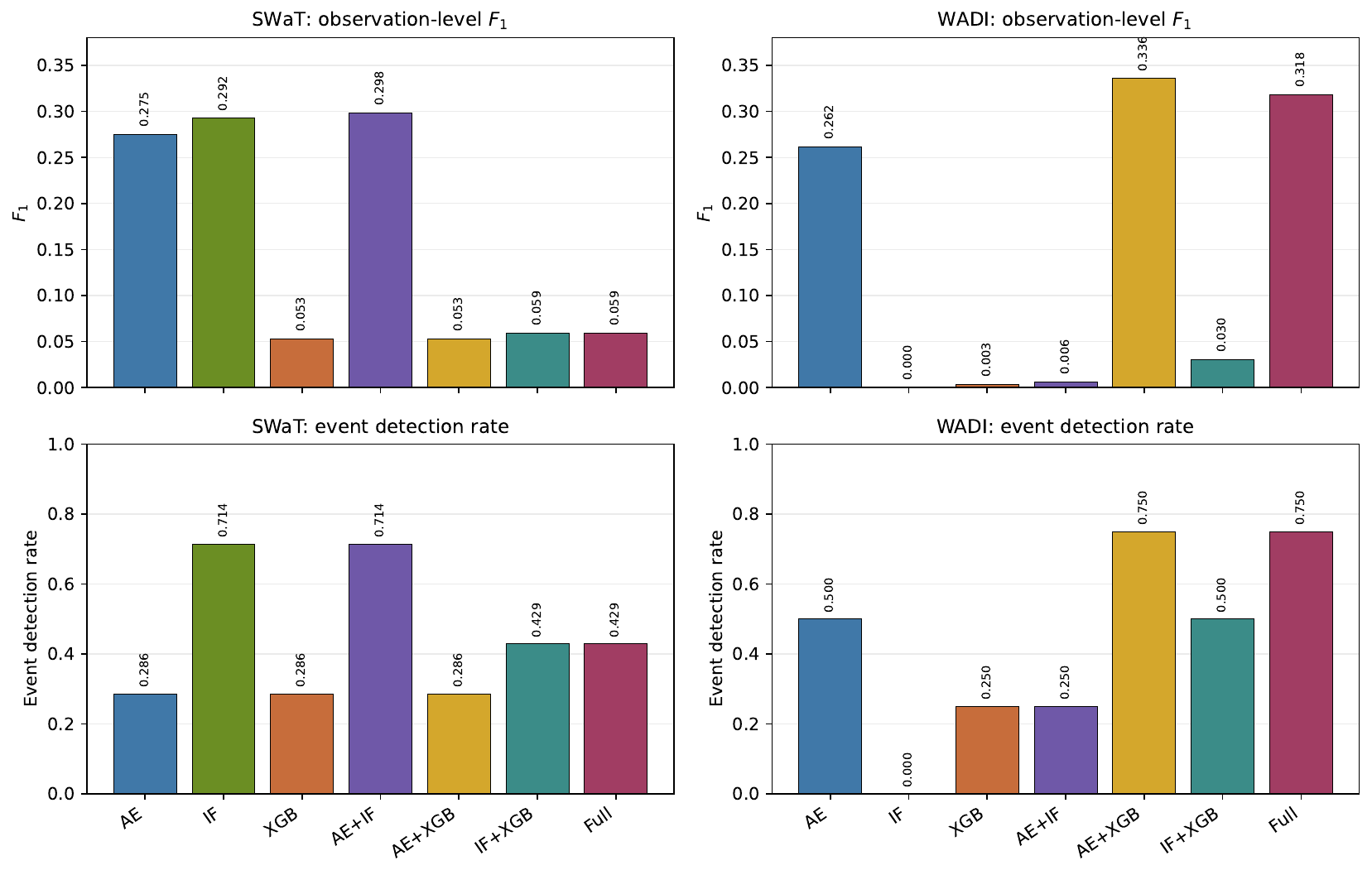}
\caption{Fusion ablation results for the SWaT and WADI untouched test partitions.}
\label{fig:fusion-ablation}
\end{figure}

On SWaT, the autoencoder-only configuration produced the highest ablation $F_1$-score of 0.3889. Isolation Forest alone and the autoencoder--Isolation-Forest combination each detected five of seven events. Configurations dominated by temporal XGBoost performed poorly on the later SWaT test period. The ablation results therefore reject the assumption that adding more detectors necessarily improves generalization. Figure~\ref{fig:fusion-ablation} visualizes the corresponding $F_1$-scores and event-detection rates for all detector combinations.

\begin{table*}[t]
\centering
\caption{Late-fusion ablation results on the untouched test partitions.}
\label{tab:fusion-ablation}
\scriptsize
\resizebox{\textwidth}{!}{%
\begin{tabular}{llrrrrrr}
\toprule
\textbf{Dataset} &
\textbf{Configuration} &
$\mathbf{w_{\mathrm{AE}}}$ &
$\mathbf{w_{\mathrm{IF}}}$ &
$\mathbf{w_{\mathrm{XGB}}}$ &
$\mathbf{F_1}$ &
\textbf{PR--AUC} &
\textbf{Events} \\
\midrule
SWaT
& AE only       & 1.00 & 0.00 & 0.00 & \textbf{0.3889} & \textbf{0.6020} & 4/7 \\
& IF only       & 0.00 & 1.00 & 0.00 & 0.2925 & 0.2622 & \textbf{5/7} \\
& XGB only      & 0.00 & 0.00 & 1.00 & 0.0527 & 0.0797 & 2/7 \\
& AE + IF       & 0.55 & 0.45 & 0.00 & 0.2981 & 0.2997 & \textbf{5/7} \\
& AE + XGB      & 0.10 & 0.00 & 0.90 & 0.0527 & 0.0800 & 2/7 \\
& IF + XGB      & 0.00 & 0.90 & 0.10 & 0.0593 & 0.1176 & 3/7 \\
& AE + IF + XGB & 0.10 & 0.80 & 0.10 & 0.0593 & 0.1150 & 2/7 \\
\midrule
WADI
& AE only       & 1.00 & 0.00 & 0.00 & 0.2615 & \textbf{0.3880} & 2/4 \\
& IF only       & 0.00 & 1.00 & 0.00 & 0.0000 & 0.1403 & 0/4 \\
& XGB only      & 0.00 & 0.00 & 1.00 & 0.0034 & 0.1565 & 1/4 \\
& AE + IF       & 0.85 & 0.15 & 0.00 & 0.0064 & 0.2421 & 1/4 \\
& AE + XGB      & 0.70 & 0.00 & 0.30 & \textbf{0.3357} & 0.2411 & \textbf{3/4} \\
& IF + XGB      & 0.00 & 0.20 & 0.80 & 0.0301 & 0.1770 & 2/4 \\
& AE + IF + XGB & 0.60 & 0.10 & 0.30 & 0.3184 & 0.2735 & \textbf{3/4} \\
\bottomrule
\end{tabular}%
}
\end{table*}

\subsection{Component and Zone Localization}

Table~\ref{tab:reconstruction-localization} reports localization performance among events detected by the proposed late-fusion ensemble. Reconstruction-based evidence achieved a top-5 component hit rate of 0.6667 and zone accuracy of 0.6667 on both datasets.

For SWaT, reconstruction evidence recovered at least one documented target among the top five components for two of the three detected events. It recovered both \texttt{AIT402} and \texttt{AIT502} for event 38 and included \texttt{FIT401} for event 40. For WADI, the method ranked \texttt{2\_MCV\_007\_CO} first for event 12 and recovered both pump targets for event 14 within the five highest-ranked components. Event 15 was assigned to the correct zone, although its documented component did not appear among the top five.

\begin{table}[!htbp]
\centering
\caption{Reconstruction-based localization among ensemble-detected test events.}
\label{tab:reconstruction-localization}
\small
\begin{tabular}{lrrrrr}
\toprule
\textbf{Dataset} &
\textbf{Top-1} &
\textbf{Top-3} &
\textbf{Top-5} &
\textbf{Recall@5} &
\textbf{Zone acc.} \\
\midrule
SWaT & 0.0000 & 0.3333 & 0.6667 & 0.6667 & 0.6667 \\
WADI & 0.3333 & 0.6667 & 0.6667 & 0.6667 & 0.6667 \\
\bottomrule
\end{tabular}
\end{table}

These results show that component ranking is more reliable when several candidates were presented than when the framework is required to identify a single component. This is consistent with the physical propagation of attacks, through which directly manipulated components and downstream process variables may exhibit related anomalies.

\subsection{SHAP-Based Explanation}

SHAP-based rankings were less consistent as physical localization evidence. As shown in Table~\ref{tab:shap-localization}, SHAP achieved a top-5 component hit rate of 0.3333 on both datasets. On SWaT, SHAP ranked \texttt{FIT401} first for event 40 but did not recover the documented targets for events 37 and 38 within the top five. On WADI, the documented target for event 12 appeared within the five highest-ranked features, but the targets of events 14 and 15 were not recovered.

\begin{table}[!htbp]
\centering
\caption{SHAP-based component and zone results among ensemble-detected events.}
\label{tab:shap-localization}
\small
\begin{tabular}{lrrrrr}
\toprule
\textbf{Dataset} &
\textbf{Top-1} &
\textbf{Top-3} &
\textbf{Top-5} &
\textbf{Recall@5} &
\textbf{Zone acc.} \\
\midrule
SWaT & 0.3333 & 0.3333 & 0.3333 & 0.3333 & 0.3333 \\
WADI & 0.0000 & 0.0000 & 0.3333 & 0.3333 & 0.6667 \\
\bottomrule
\end{tabular}
\end{table}

SHAP remains valuable because it identifies the temporal variables that influenced the supervised detector. However, predictive importance should not be interpreted as proof that a feature represents the component manipulated by the adversary. Reconstruction error and SHAP consequently provide complementary rather than interchangeable evidence.

\begin{figure*}[t]
\centering
\begin{minipage}{0.49\textwidth}
\centering
\includegraphics[width=\linewidth]{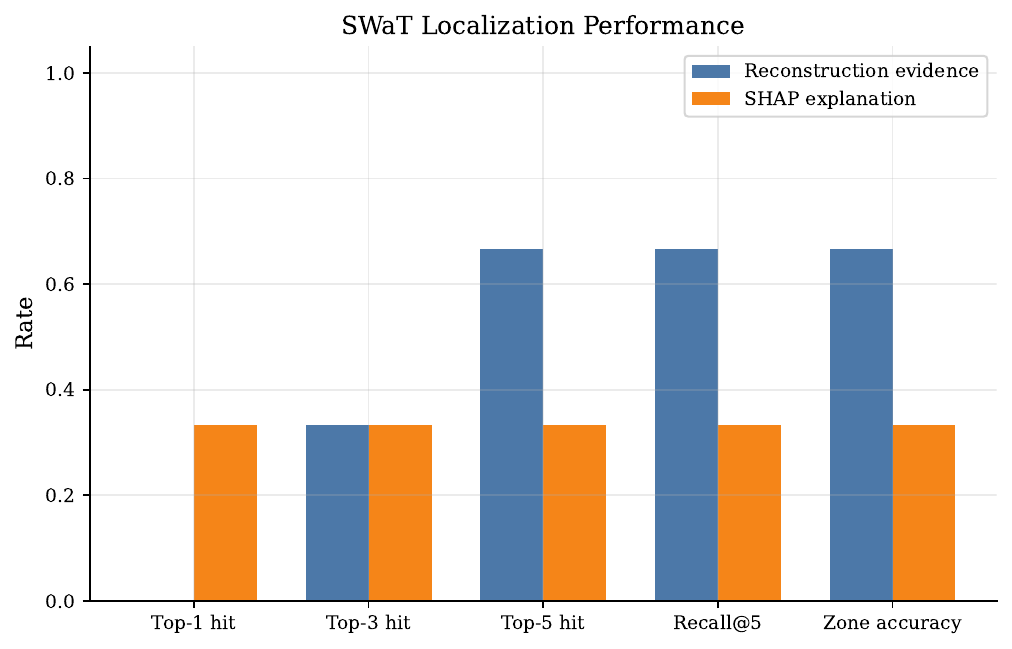}
\end{minipage}\hfill
\begin{minipage}{0.49\textwidth}
\centering
\includegraphics[width=\linewidth]{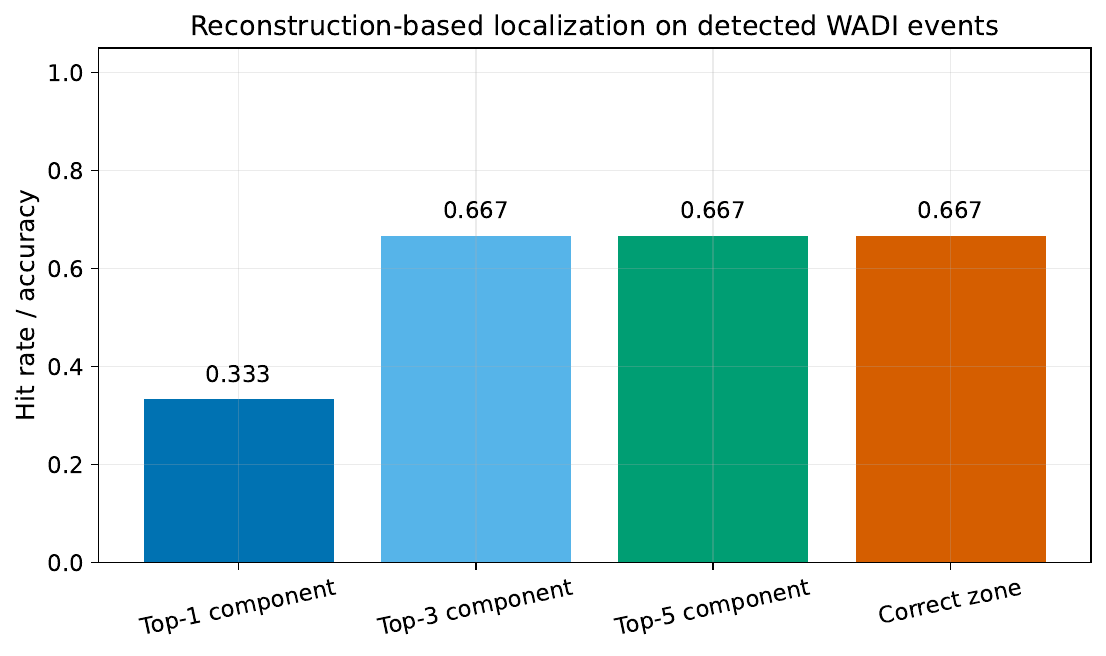}
\end{minipage}
\caption{Dataset-specific localization performance among late-fusion ensemble-detected test events: reconstruction- and SHAP-based results for SWaT (left), and reconstruction-based component and zone localization for WADI (right).}
\label{fig:dataset-localization}
\end{figure*}

\begin{figure}[!htbp]
\centering
\includegraphics[width=0.88\textwidth]{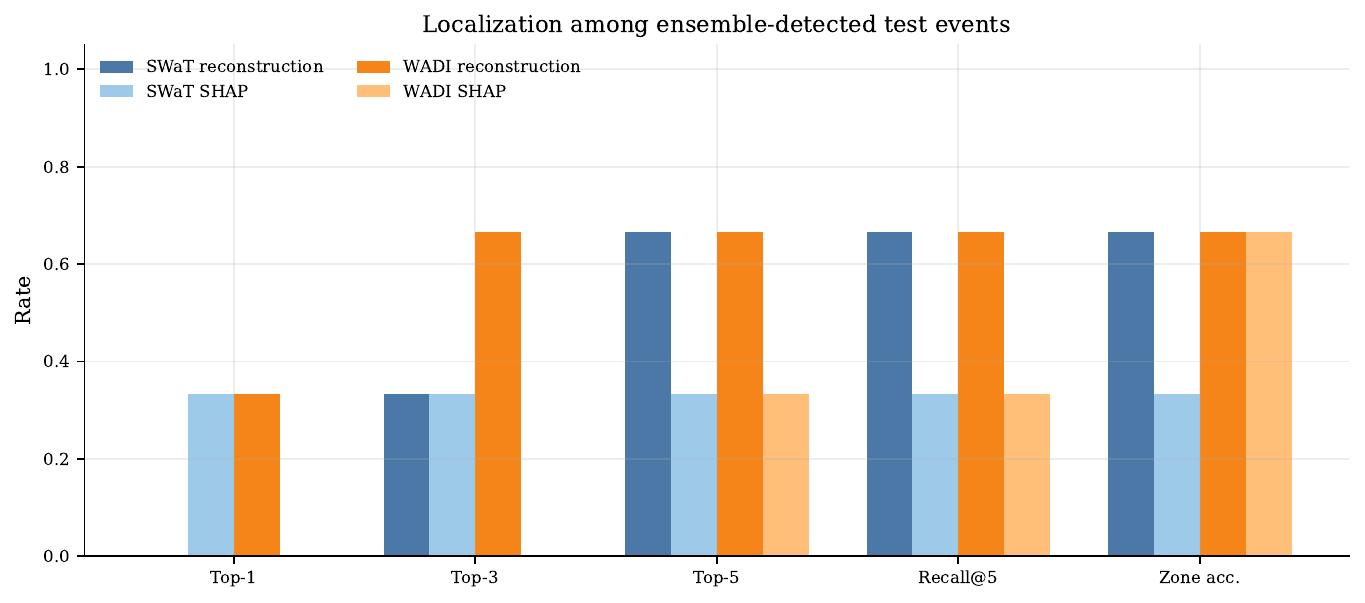}
\caption{Comparison of reconstruction- and SHAP-based component and zone results among ensemble-detected events.}
\label{fig:localization-comparison}
\end{figure}

The dataset-specific localization panels in Figure~\ref{fig:dataset-localization} show the same pattern at full resolution. Reconstruction evidence improved as the candidate list expanded from top-1 to top-5, while SHAP remained comparatively flat. These localization values apply only to events detected by the ensemble and must therefore be interpreted together with event coverage. Figure~\ref{fig:localization-comparison} summarizes the reconstruction- and SHAP-based localization results across both datasets.

\section{Comparison with Previous Studies}
\label{sec:comparison-previous}

Previous research has approached cyber-physical attack detection in water
infrastructure using statistical, machine-learning, deep-learning, and
process-aware methods. For example, \cite{goh2017anomaly} applied recurrent
neural networks with CUSUM analysis to model temporal behaviour in SWaT,
whereas  \cite{kravchik2018detecting} used a
one-dimensional convolutional neural network to detect attacks from
multivariate process sequences. \cite{li2019madgan} subsequently
introduced MAD-GAN for unsupervised multivariate anomaly detection on SWaT
and WADI.  \cite{elnour2020dual} combined two Isolation Forest
models operating on raw and PCA-transformed measurements, demonstrating the
value of complementary representations for normal-behaviour modelling.

Other studies emphasized detector combination, operational evaluation, or
physical process knowledge. \cite{taormina2018battle}
established the BATADAL benchmark for evaluating attack detection and
timeliness in water-distribution networks. Using the same benchmark,
 \cite{ramotsoela2019attack} combined Local Outlier Factor
and Subspace Outlier Detection scores through quadratic discriminant
analysis.  \cite{adepu2021distributed} instead used
distributed process invariants derived from the physical design of SWaT,
providing a process-aware approach to detecting coordinated attacks.

\begin{landscape}
\begin{table}[p]
\centering
\caption{Comparison with representative cyber-physical attack-detection
studies in water infrastructure.}
\label{tab:comparison-previous-studies}

\scriptsize
\renewcommand{\arraystretch}{1.03}
\setlength{\tabcolsep}{2.4pt}

\begin{tabularx}{\linewidth}{
    @{}
    >{\raggedright\arraybackslash}p{2.3cm}
    >{\raggedright\arraybackslash}p{1.45cm}
    >{\raggedright\arraybackslash}p{3.1cm}
    >{\centering\arraybackslash}p{1.55cm}
    >{\centering\arraybackslash}p{1.35cm}
    >{\centering\arraybackslash}p{1.65cm}
    >{\centering\arraybackslash}p{1.55cm}
    >{\raggedright\arraybackslash}X
    @{}
}
\toprule
\textbf{Study} &
\textbf{Dataset} &
\textbf{Principal method} &
\textbf{Temporal or event-safe split} &
\textbf{Event/delay evaluation} &
\textbf{Component or zone localization} &
\textbf{Explanation evidence} &
\textbf{Principal distinction} \\
\midrule

 \cite{goh2017anomaly}
& SWaT
& RNN prediction and CUSUM
& Not reported
& Limited
& Sensor-level
& No
& Temporal process prediction and attacked-sensor analysis. \\

 \cite{kravchik2018detecting}
& SWaT
& One-dimensional CNN
& Not reported
& Attack coverage
& No
& No
& Deep-learning detection from multivariate process sequences. \\

\cite{taormina2018battle}
& BATADAL
& Statistical and machine-learning detector benchmark
& Scenario-based
& Yes
& Limited
& No
& Competition evaluation for example, detection timeliness. \\

\cite{ramotsoela2019attack}
& BATADAL
& LOF and SOD scores combined through QDA
& Scenario-based
& Yes
& No
& No
& Combination of complementary outlier detectors. \\

\cite{li2019madgan}
& SWaT, WADI
& LSTM-based generative adversarial network
& Time-series
& Not reported
& No
& Score-based
& Unsupervised detection using reconstruction and discrimination. \\

 \cite{elnour2020dual}
& SWaT, WADI
& Dual Isolation Forest on raw and PCA representations
& Not reported
& Not reported
& No
& No
& Normal-only detection using complementary feature spaces. \\

 \cite{adepu2021distributed}
& SWaT
& Distributed process-invariant monitors
& Attack scenarios
& Attack coverage
& Process-stage
& Process rules
& Physics- and design-aware detection of coordinated attacks. \\

\cite{zhao2024graph}
& SWaT, WADI
& Graph attention, GRU, and Informer
& Time-series
& Not reported
& Feature-level
& Attention
& Joint spatial and temporal relationship modelling. \\

\cite{xu2024deepint}
& SWaT, WADI
& Deep interaction interpretation
& Not reported
& Not reported
& Component-level
& Interaction evidence
& Interpretation of relationships among affected components. \\

 \cite{lin2025multilevel}
& SWaT, WADI
& Multi-level physical and controller graph attention
& Time-series
& Not reported
& Process-level
& Attention
& Graph-based detection and physical-process localization. \\

 \cite{hussain2026piwad}
& SWaT, WADI, BATADAL
& Temporal AE, physics energy, Mahalanobis distance, and late fusion
& Episode-disjoint analysis
& Episode detection; no delay
& No
& Physics-derived scores
& Physics-informed fusion with robustness and edge-deployment analyses. \\

\midrule

\textbf{Proposed CPS-ADL}
& \textbf{SWaT, WADI}
& \textbf{AE, IF, temporal XGBoost, and validation-calibrated fusion}
& \textbf{Forward-chronological and event-safe}
& \textbf{Coverage and delay}
& \textbf{Component and zone}
& \textbf{SHAP and reconstruction evidence}
& \textbf{Untouched-test detection, event coverage, delay, localization,
explanation, and cross-dataset ablation.} \\

\bottomrule
\end{tabularx}
\end{table}
\end{landscape}

More recent research has incorporated graph learning, interpretation, and
physics-informed detection.  \cite{zhao2024graph} combined graph
attention, recurrent modelling, and the Informer architecture to capture
spatial and temporal dependencies in SWaT and WADI. 
\cite{xu2024deepint} examined relationships among affected components to
improve anomaly interpretation, whereas 
\cite{lin2025multilevel} represented physical processes and controllers
through a multi-level graph-attention model. 
\cite{hussain2026piwad} proposed PIWAD, which combined a temporal
autoencoder, physics-derived energy, and Mahalanobis-distance evidence
through validation-calibrated late fusion. PIWAD also examined
attack-episode-disjoint evaluation, adaptive attacks, contaminated
training, concept drift, and edge deployment. However, its
episode-disjoint analysis was not a forward-chronological untouched-test
evaluation, and it did not jointly report detection delay and documented
component- and zone-level localization.

In contrast, the present study (CPS-ADL framework) combines normal-only and supervised
detectors through validation-calibrated late fusion and evaluates them
using forward-chronological, event-safe partitions. In addition to the
observation-level metrics, the evaluation has considered unseen-event
coverage, detection delay, component and zone localization,
reconstruction-based localization evidence, SHAP-based predictive
explanations, and detector ablation across SWaT and WADI.
Table~\ref{tab:comparison-previous-studies} summarizes these methodological
differences. The comparison used in Table~\ref{tab:comparison-previous-studies}  is qualitative because the studies used
different dataset versions, partitions, attack definitions, thresholds,
and evaluation protocols and as a result  their reported numerical results
are not directly comparable.

\section{Discussion}
\label{sec:discussion}

The experiments conducted in this paper have revealed substantial differences between validation
performance, observation-level test performance, event coverage, and
physical localization. No detector dominated both infrastructures, and
improvements during validation did not necessarily transfer to
chronologically later attacks. These findings support a
multidimensional evaluation in which ranking quality, thresholded
detection, event coverage, delay, and localization are considered
together rather than reduced to a single aggregate metric.

On WADI, late fusion ensemble achieved the strongest $F_1$-score, ROC--AUC,
balanced accuracy, and event coverage, detecting three of four unseen
events with a median delay of 25s. Figure~\ref{fig:calibrated-score-streams}
helps explain this outcome. The autoencoder, Isolation Forest, and
temporal XGBoost exhibited different temporal responses, allowing their
calibrated scores to provide complementary evidence. Nevertheless, many
attack observations remained below the validation-selected fusion
threshold. Late fusion therefore achieved broad event coverage through
relatively short threshold crossings rather than sustained detection
throughout each attack interval, explaining why event-level performance
was stronger than the observation-level recall of 0.2240.

SWaT exhibited a different pattern. The autoencoder provided the
strongest ranking and precision, whereas Isolation Forest detected five
of seven events with a median delay of 38s. The fused model detected
only three events and achieved limited observation-level performance.
As shown in Figure~\ref{fig:calibrated-score-streams}, several SWaT
attacks produced weak or transient fused responses, while elevated
scores also occurred outside documented attack intervals. The
validation-selected fusion rule was dominated by Isolation Forest, but
the addition of temporal XGBoost evidence did not improve transfer to
the later attacks. This result indicates that a detector combination
can improve validation ranking while weakening thresholded performance
under temporal distribution shift.

The ablation results reinforce this interpretation (See Section 6.3). Detector
combinations were not consistently superior to their strongest
constituent models, and the most effective configuration varied between
SWaT and WADI. Fusion was beneficial when detector errors and responses
were complementary, as observed on WADI, but offered limited value when
their score relationships changed between validation and testing.
Detector diversity alone was therefore insufficient; the usefulness of
fusion depended on whether that diversity remained informative under
the later operating regime.

The difference between ranking and thresholded performance is also
operationally important. ROC--AUC and PR--AUC measure the ordering of
attack and normal observations across possible thresholds, whereas
deployed alerts depend on one validation-selected threshold. A model
may consequently rank attacks reasonably well but detect few events
when its score distribution changes. Conversely, a short threshold
crossing can mark an event as detected even when most observations
within that event remain below the threshold. Reporting both
observation- and event-level outcomes therefore prevents either form of
performance from being interpreted in isolation.

The localization results further demonstrate that detection and
diagnosis are related but distinct tasks. Among ensemble-detected
events, reconstruction evidence placed a documented target among the
five highest-ranked components and identified an affected zone for
66.67\% of events on both datasets. Lower top-1 performance was
consistent with physical propagation because manipulation of one
component can produce stronger deviations in downstream sensors and
actuators. Localized alerts should therefore present ranked candidate
components and process-zone evidence rather than claim certainty about
a single attack origin.

Reconstruction evidence was more effective for physical localization
than direct SHAP ranking because the two methods answered different
questions. Reconstruction error measured feature-level departure from
learned normal relationships, whereas SHAP described how each feature
influenced the temporal XGBoost prediction. A feature could strongly
influence the classifier because it captured a downstream consequence
or correlated process response without being the compromised component.
SHAP should therefore support interpretation of the generated alert but
should not be treated as causal proof of the attack location.

The findings complement previous work on data-driven, process-aware,
and fusion-based water-system monitoring. In particular, PIWAD combined
physics-derived and learned anomaly evidence and demonstrated the value
of validation-calibrated fusion and robustness analysis \cite{hussain2026piwad}. The present
results similarly show that complementary evidence can improve
detection, but also demonstrate that such improvement is not guaranteed
under forward-chronological testing. The principal distinction of
CPS-ADL framework lies in evaluating complete unseen events together with
detection delay, documented component and zone localization, predictive
explanation, and cross-dataset ablation. Direct numerical comparison
remains inappropriate because previous studies employed different
dataset versions, partitions, labels, thresholds, and evaluation
protocols.

Several operational implications follow. Validation performance should
not be regarded as permanent evidence of deployment effectiveness
because process regimes, attack prevalence, and detector-score
relationships can change. Fusion weights and thresholds should be
accompanied by drift monitoring and periodically recalibrated using
recent legitimate operating data. Individual detector scores should
also remain visible alongside the fused decision. Persistent
disagreement among detectors may indicate distribution shift, a novel
attack mechanism, or degradation in one detector and can therefore
provide useful evidence for operator review.

\subsection{Limitations and Threats to Validity}
\label{sec:limitations}

SWaT and WADI were controlled testbeds and cannot represent every topology, communication architecture, operational condition, or adversarial strategy found in production water utilities. The untouched test partitions contain only seven SWaT events and four WADI events. Localization values such as 0.6667 consequently represent two successful outcomes among three ensemble-detected events and should not be interpreted as precise population estimates.

The official datasets also contain documentation and measurement inconsistencies. One SWaT embedded interval lacks component metadata, \texttt{MV504} is not present among the recorded variables, and WADI required correction of a persistent measurement-scale discontinuity. These decisions were audited, but alternative reconciliation policies could affect the resulting labels.

The one-percent false-positive constraint is enforced on validation data and does not guarantee the same FPR under temporal distribution shift. Localization is conditional on successful detection and cannot recover missed events. Reconstruction evidence may identify downstream physical effects rather than the initially compromised component, while SHAP explains model behavior rather than causality. Finally, the selected fusion weights were dataset-specific; deployment in another infrastructure would require local calibration and independent evaluation.

\section{Conclusion and Future Work}\label{sec:conclusion}

This paper presented an explainable CPS-ADL framework for cyber-physical attack detection and localization in critical water infrastructure. The evaluation used official SWaT and WADI data, reconciled scenario metadata, event-safe chronological partitions, validation-selected thresholds, and untouched test events. Late fusion produced the strongest WADI $F_1$, ROC--AUC, and event coverage, but it did not dominate on SWaT, where the autoencoder provided the best ranking and precision and Isolation Forest detected the most events. This mixed outcome is more informative than a universal superiority claim: complementary scores were valuable, but their calibration is infrastructure- and regime-dependent.

Reconstruction-based evidence localized a documented component within the top five and identified the correct process zone for two-thirds of ensemble-detected events on both datasets. SHAP remained useful for explaining the supervised detector but was less reliable as a direct localizer. Future work should evaluate adaptive calibration, causal process graphs, uncertainty-aware alert ranking, cross-site transfer, and online learning that distinguishes legitimate regime changes from malicious manipulation. Evaluation oflonger operational traces and additional water and industrial-control datasets is also needed.

\section*{Acknowledgments}
The author acknowledges the Department of Computer Science and Engineering at the University of Colorado Denver for supporting this research and  Centre for Research in Cyber Security, iTrust for providing the datasets. The interpretations and conclusions were those of the author.

\section*{Funding}
No funding was received for this work.

\section*{Data availability}
SWaT and WADI were controlled-access research datasets distributed by their respective custodians (iTrust). The paper reports the preprocessing, event reconciliation, partitions, and evaluation protocol required to reproduce the analysis after authorized access is obtained.

\section*{Competing interests}
The author declares no competing interests.

\bibliographystyle{unsrtnat}
\bibliography{references}  %%% Uncomment this line and comment out the ``thebibliography'' section below to use the external .bib file (using bibtex) .

@techreport{nist80082r3,
  author      = {Stouffer, Keith and Pease, Michael and Tang, CheeYee and
                 Zimmerman, Timothy and Pillitteri, Victoria and
                 Lightman, Suzanne and Hahn, Adam and Saravia, Stephanie and
                 Sherule, Aslam and Thompson, Michael},
  title       = {Guide to Operational Technology ({OT}) Security},
  institution = {National Institute of Standards and Technology},
  number      = {NIST Special Publication 800-82 Revision 3},
  year        = {2023},
  doi         = {10.6028/NIST.SP.800-82r3},
  url         = {https://doi.org/10.6028/NIST.SP.800-82r3}
}

@inproceedings{goh2017anomaly,
  author    = {Goh, Jonathan and Adepu, Sridhar and Tan, Marcus and Lee, Zi Shan},
  title     = {Anomaly Detection in Cyber Physical Systems Using Recurrent Neural Networks},
  booktitle = {2017 IEEE 18th International Symposium on High Assurance Systems Engineering (HASE)},
  pages     = {140--145},
  year      = {2017},
  publisher = {IEEE},
  doi       = {10.1109/HASE.2017.36},
  url       = {https://doi.org/10.1109/HASE.2017.36}
}

@inproceedings{kravchik2018detecting,
  author    = {Kravchik, Moshe and Shabtai, Asaf},
  title     = {Detecting Cyber Attacks in Industrial Control Systems Using Convolutional Neural Networks},
  booktitle = {Proceedings of the 2018 Workshop on Cyber-Physical Systems Security and Privacy},
  pages     = {72--83},
  year      = {2018},
  publisher = {Association for Computing Machinery},
  doi       = {10.1145/3264888.3264896},
  url       = {https://doi.org/10.1145/3264888.3264896}
}

@article{taormina2018battle,
  author  = {Taormina, Riccardo and Galelli, Stefano and
             Tippenhauer, Nils Ole and others},
  title   = {Battle of the Attack Detection Algorithms: Disclosing
             Cyber Attacks on Water Distribution Networks},
  journal = {Journal of Water Resources Planning and Management},
  volume  = {144},
  number  = {8},
  pages   = {04018048},
  year    = {2018},
  doi     = {10.1061/(ASCE)WR.1943-5452.0000969},
  url     = {https://doi.org/10.1061/(ASCE)WR.1943-5452.0000969}
}

@article{hussain2026piwad,
  author  = {Hussain, Saddam and Uddin, Mueen and Mumtaz, Shahid and Khan, Muhammad Attique and Shorfuzzaman, Mohammad and Alanazi, Meshari Huwaytim},
  title   = {{PIWAD}: A Physics-Informed Framework for Cyber-Physical Attack Detection in {IoT}-Enabled Water Systems},
  journal = {IEEE Internet of Things Journal},
  year    = {2026},
  note    = {Early Access},
  doi     = {10.1109/JIOT.2026.3745593},
  url     = {https://doi.org/10.1109/JIOT.2026.3745593}
}

@article{adepu2021distributed,
  author  = {Adepu, Sridhar and Mathur, Aditya P.},
  title   = {Distributed Attack Detection in a Water Treatment Plant: Method and Case Study},
  journal = {IEEE Transactions on Dependable and Secure Computing},
  volume  = {18},
  number  = {1},
  pages   = {86--99},
  year    = {2021},
  doi     = {10.1109/TDSC.2018.2875008},
  url     = {https://doi.org/10.1109/TDSC.2018.2875008}
}

@misc{mnit2026waterattack,
  author       = {{Minnesota IT Services}},
  title        = {State Partners Coordinate Response to Cyberattack Affecting Minnesota Water Systems},
  year         = {2026},
  month        = jul,
  day          = {28},
  howpublished = {State of Minnesota},
  url          = {https://content.govdelivery.com/accounts/MNIT/bulletins/42281a6},
  note         = {Accessed: 2026-11-25}
}

@inproceedings{li2019madgan,
  author    = {Li, Dan and Chen, Dacheng and Jin, Baihong and Shi, Lei and Goh, Jonathan and Ng, See-Kiong},
  title     = {{MAD-GAN}: Multivariate Anomaly Detection for Time Series Data with Generative Adversarial Networks},
  booktitle = {Artificial Neural Networks and Machine Learning -- ICANN 2019},
  series    = {Lecture Notes in Computer Science},
  volume    = {11730},
  pages     = {703--716},
  year      = {2019},
  publisher = {Springer},
  doi       = {10.1007/978-3-030-30490-4_56},
  url       = {https://doi.org/10.1007/978-3-030-30490-4_56}
}

@article{lin2025multilevel,
  author  = {Lin, Longxin and Gu, Anyang and Min, Feiyan and Zhou, Shan},
  title   = {Multi-Level Graph Attention Network-Based Anomaly Detection in Industrial Control System},
  journal = {Actuators},
  volume  = {14},
  number  = {5},
  pages   = {210},
  year    = {2025},
  doi     = {10.3390/act14050210},
  url     = {https://doi.org/10.3390/act14050210}
}

@article{xu2024deepint,
  author  = {Xu, Lijuan and Han, Ziyu and Wang, Zhen and Zhao, Dawei},
  title   = {Finding Component Relationships: A Deep-Learning-Based Anomaly Detection Interpreter},
  journal = {IEEE Transactions on Computational Social Systems},
  volume  = {11},
  number  = {3},
  pages   = {4149--4162},
  year    = {2024},
  doi     = {10.1109/TCSS.2024.3360435},
  url     = {https://doi.org/10.1109/TCSS.2024.3360435}
}

@article{zhao2024graph,
  author  = {Zhao, Mengmeng and Peng, Haipeng and Li, Lixiang and Ren, Yeqing},
  title   = {Graph Attention Network and Informer for Multivariate Time Series Anomaly Detection},
  journal = {Sensors},
  volume  = {24},
  number  = {5},
  pages   = {1522},
  year    = {2024},
  doi     = {10.3390/s24051522},
  url     = {https://doi.org/10.3390/s24051522}
}

@article{elnour2020dual,
  author  = {Elnour, Mariam and Meskin, Nader and Khan, Khaled and Jain, Raj},
  title   = {A Dual-Isolation-Forests-Based Attack Detection Framework for Industrial Control Systems},
  journal = {IEEE Access},
  volume  = {8},
  pages   = {36639--36651},
  year    = {2020},
  doi     = {10.1109/ACCESS.2020.2975066},
  url     = {https://doi.org/10.1109/ACCESS.2020.2975066}
}

@article{eliades2024smart,
  author    = {Eliades, Demetrios G. and Malialis, Kleanthis and
               Vrachimis, Stelios and Polycarpou, Marios M.},
  title     = {Smart Water Networks as Cyber-Physical-Socio-Environmental Systems},
  journal   = {IEEE Transactions on Industrial Cyber-Physical Systems},
  volume    = {3},
  pages     = {95--105},
  year      = {2024},
  publisher = {IEEE},
  doi       = {10.1109/TICPS.2024.3520558},
  url       = {https://doi.org/10.1109/TICPS.2024.3520558}
}

@inproceedings{mathur2016swat,
  author    = {Aditya P. Mathur and Nils Ole Tippenhauer},
  title     = {{SWaT}: A Water Treatment Testbed for Research and
               Training on {ICS} Security},
  booktitle = {2016 International Workshop on Cyber-Physical Systems
               for Smart Water Networks (CySWater)},
  pages     = {31--36},
  year      = {2016},
  publisher = {IEEE},
  doi       = {10.1109/CySWater.2016.7469060}
}

@article{teixeira2015secure,
  author  = {Andr{\'e} Teixeira and Iman Shames and Henrik Sandberg and
             Karl H. Johansson},
  title   = {A Secure Control Framework for Resource-Limited Adversaries},
  journal = {Automatica},
  volume  = {51},
  pages   = {135--148},
  year    = {2015},
  doi     = {10.1016/j.automatica.2014.10.067}
}

@article{hu2019stealthy,
  author  = {Yan Hu and Hong Li and Hong Yang and Yuyan Sun and
             Limin Sun and Zhiliang Wang},
  title   = {Detecting Stealthy Attacks Against Industrial Control
             Systems Based on Residual Skewness Analysis},
  journal = {EURASIP Journal on Wireless Communications and Networking},
  volume  = {2019},
  number  = {1},
  pages   = {74},
  year    = {2019},
  doi     = {10.1186/s13638-019-1389-1}
}

@incollection{govil2017ladder,
  author    = {Naman Govil and Anand Agrawal and Nils Ole Tippenhauer},
  title     = {On Ladder Logic Bombs in Industrial Control Systems},
  booktitle = {Computer Security},
  series    = {Lecture Notes in Computer Science},
  volume    = {10683},
  pages     = {110--126},
  publisher = {Springer},
  year      = {2017},
  doi       = {10.1007/978-3-319-72817-9_8}
}

@article{adepu2019wadi,
  author  = {Sridhar Adepu and Venkata Reddy Palleti and
             Gyanendra Mishra and Aditya Mathur},
  title   = {Investigation of Cyber Attacks on a Water Distribution System},
  year    = {2019},
  journal = {arXiv preprint arXiv:1906.02279},
  eprint  = {1906.02279},
  archivePrefix = {arXiv},
  primaryClass  = {cs.CR},
  url     = {https://arxiv.org/abs/1906.02279}
}

@article{taormina2018batadal,
  author  = {Taormina, Riccardo and Galelli, Stefano and Tippenhauer, Nils Ole and Salomons, Elad and Ostfeld, Avi and Eliades, Demetrios G. and Aghashahi, Mohsen and Sundararajan, Raanju and Pourahmadi, Mohsen and Banks, M. Katherine and Brentan, Branko M. and Campbell, Enrique and Lima, G. and Manzi, D. and Ayala-Cabrera, D. and Herrera, M. and Montalvo, I. and Izquierdo, J. and Brdys, E. L.},
  title   = {Battle of the Attack Detection Algorithms: Disclosing Cyber Attacks on Water Distribution Networks},
  journal = {Journal of Water Resources Planning and Management},
  volume  = {144},
  number  = {8},
  pages   = {04018048},
  year    = {2018},
  doi     = {10.1061/(ASCE)WR.1943-5452.0000969}
}

@inproceedings{goh2017swat,
  author    = {Goh, Jonathan and Adepu, Sridhar and Tan, Marcus and Lee, Zi Shan},
  title     = {Anomaly Detection in Cyber Physical Systems Using Recurrent Neural Networks},
  booktitle = {2017 IEEE 18th International Symposium on High Assurance Systems Engineering},
  pages     = {140--145},
  year      = {2017},
  publisher = {IEEE},
  doi       = {10.1109/HASE.2017.36}
}

@inproceedings{ahmed2017wadi,
  author    = {Ahmed, Chuadhry Mujeeb and Palleti, Venkata Reddy and Mathur, Aditya P.},
  title     = {{WADI}: A Water Distribution Testbed for Research in the Design of Secure Cyber Physical Systems},
  booktitle = {Proceedings of the 3rd International Workshop on Cyber-Physical Systems for Smart Water Networks},
  pages     = {25--28},
  year      = {2017},
  publisher = {Association for Computing Machinery},
  doi       = {10.1145/3055366.3055375}
}

@article{ramotsoela2019attack,
  author  = {Ramotsoela, Daniel T. and Hancke, Gerhard P. and Abu-Mahfouz, Adnan M.},
  title   = {Attack Detection in Water Distribution Systems Using Machine Learning},
  journal = {Human-centric Computing and Information Sciences},
  volume  = {9},
  number  = {1},
  pages   = {13},
  year    = {2019},
  doi     = {10.1186/s13673-019-0175-8}
}

@inproceedings{liu2008isolation,
  author    = {Liu, Fei Tony and Ting, Kai Ming and Zhou, Zhi-Hua},
  title     = {Isolation Forest},
  booktitle = {2008 Eighth IEEE International Conference on Data Mining},
  pages     = {413--422},
  year      = {2008},
  publisher = {IEEE},
  doi       = {10.1109/ICDM.2008.17}
}

@techreport{epa2024waterot,
  author      = {{U.S. Environmental Protection Agency}},
  title       = {Assessing if a Water and Wastewater System Has Operational Technology},
  institution = {U.S. Environmental Protection Agency, Office of Water},
  number      = {EPA-810-F-23-031},
  year        = {2024},
  month       = jan,
  url         = {https://www.epa.gov/system/files/documents/2024-03/assessing-if-a-wws-has-ot_508_c.pdf},
  note        = {Accessed: 2026-11-26}
}

@inproceedings{chen2016xgboost,
  author    = {Chen, Tianqi and Guestrin, Carlos},
  title     = {{XGBoost}: A Scalable Tree Boosting System},
  booktitle = {Proceedings of the 22nd ACM SIGKDD International Conference on Knowledge Discovery and Data Mining},
  pages     = {785--794},
  year      = {2016},
  publisher = {Association for Computing Machinery},
  doi       = {10.1145/2939672.2939785}
}

@inproceedings{lundberg2017unified,
  author    = {Lundberg, Scott M. and Lee, Su-In},
  title     = {A Unified Approach to Interpreting Model Predictions},
  booktitle = {Advances in Neural Information Processing Systems},
  volume    = {30},
  pages     = {4765--4774},
  year      = {2017},
  url       = {https://proceedings.neurips.cc/paper/2017/hash/8a20a8621978632d76c43dfd28b67767-Abstract.html}
}

@article{saito2015precision,
  author  = {Saito, Takaya and Rehmsmeier, Marc},
  title   = {The Precision-Recall Plot Is More Informative than the ROC Plot When Evaluating Binary Classifiers on Imbalanced Datasets},
  journal = {PLOS ONE},
  volume  = {10},
  number  = {3},
  pages   = {e0118432},
  year    = {2015},
  doi     = {10.1371/journal.pone.0118432}
}

%%% Uncomment this section and comment out the \bibliography{references} line above to use inline references.
% \begin{thebibliography}{1}

% 	\bibitem{kour2014real}
% 	George Kour and Raid Saabne.
% 	\newblock Real-time segmentation of on-line handwritten arabic script.
% 	\newblock In {\em Frontiers in Handwriting Recognition (ICFHR), 2014 14th
% 			International Conference on}, pages 417--422. IEEE, 2014.

% 	\bibitem{kour2014fast}
% 	George Kour and Raid Saabne.
% 	\newblock Fast classification of handwritten on-line arabic characters.
% 	\newblock In {\em Soft Computing and Pattern Recognition (SoCPaR), 2014 6th
% 			International Conference of}, pages 312--318. IEEE, 2014.

% 	\bibitem{hadash2018estimate}
% 	Guy Hadash, Einat Kermany, Boaz Carmeli, Ofer Lavi, George Kour, and Alon
% 	Jacovi.
% 	\newblock Estimate and replace: A novel approach to integrating deep neural
% 	networks with existing applications.
% 	\newblock {\em arXiv preprint arXiv:1804.09028}, 2018.

% \end{thebibliography}

\end{document}